\PassOptionsToPackage{unicode}{hyperref}
\PassOptionsToPackage{hyphens}{url}

\documentclass[11pt,a4paper,onecolumn]{article}

\usepackage{amsmath,amssymb}
\usepackage{mathtools}
\usepackage{amsthm}
\usepackage{siunitx}
\usepackage{caption}
\IfFileExists{microtype.sty}{\usepackage[expansion=false]{microtype}}{}
\usepackage{xcolor}
\usepackage[margin=1in]{geometry}

\usepackage{graphicx}

\usepackage[numbers,sort&compress]{natbib}
\usepackage{longtable,booktabs}
\usepackage{calc}

\newcommand{\keywords}[1]{\begin{center}\small\textbf{Keywords:} #1\end{center}}

\usepackage{bookmark}
\usepackage{doi}

\usepackage{authblk}

\usepackage{orcidlink}
\IfFileExists{xurl.sty}{\usepackage{xurl}}{}
\hypersetup{
  pdftitle={Exterior stability and mass inflation of inner-extremal regular black holes in two-scale nonlinear electrodynamics},
  pdfkeywords={Inner-extremal regular black holes; Two-scale nonlinear electrodynamics; Mass inflation; Black hole stability; Inner horizon},
  pdfauthor={I. Ezzaki; H. Lekbich; A. Benami; A. El Boukili; Y. Errazzouki},
  pdfsubject={Exterior stability and mass inflation of inner-extremal regular black holes in two-scale nonlinear electrodynamics},
  pdflang={en},
  pdfdisplaydoctitle=true,
  colorlinks=true,
  linkcolor=red,
  citecolor=blue,
  urlcolor=blue,
  breaklinks=true,
  pdfcreator={xelatex via Pandoc}
}

\providecommand{\eqstatus}[2]{}

\begin{document}

\title{Exterior stability and mass inflation of inner-extremal regular black holes in two-scale nonlinear electrodynamics}
\author[1,2,*]{I. Ezzaki\,\orcidlink{0009-0005-3476-1873}}
\author[1,**]{H. Lekbich\,\orcidlink{0009-0009-6079-0394}}
\author[2]{A. Benami\,\orcidlink{0000-0001-5516-5660}}
\author[1,***]{A. El Boukili\,\orcidlink{0000-0002-3277-9640}}
\author[3]{Y. Errazzouki\,\orcidlink{0009-0000-4485-7397}}
\affil[1]{PMRA team, SIMED Laboratory, Faculty of Sciences and Techniques, Errachidia, Moulay Ismail University of Meknes, Morocco}
\affil[2]{OTEA team, SIMED Laboratory, Faculty of Sciences and Techniques, Errachidia, Moulay Ismail University of Meknes, Morocco}
\affil[3]{High Energy Physics, Astrophysics and Geosciences Laboratory, Faculty of Sciences Semlalia, Cadi Ayyad University, Marrakech, Morocco}
\affil[ ]{\textbf{Contact authors:}}
\affil[*]{ \href{mailto:is.ezzaki@edu.umi.ac.ma}{\nolinkurl{is.ezzaki@edu.umi.ac.ma}}}
\affil[**]{ \href{mailto:h.lekbich@edu.umi.ac.ma}{\nolinkurl{h.lekbich@edu.umi.ac.ma}}}
\affil[***]{ \href{mailto:a.elboukili@umi.ac.ma}{\nolinkurl{a.elboukili@umi.ac.ma}}}

\date{}

\maketitle
\begin{abstract}
Inner-extremal regular black holes are proposed to avoid mass inflation by having vanishing surface gravity at the inner horizon. We study their existence and exterior stability in a fixed theory of nonlinear electrodynamics coupled to Einstein gravity. We construct a Lagrangian with two length scales and the Maxwell limit, and we find exact magnetic solutions with a regular center, a triple inner horizon and a simple event horizon. This configuration exists only if the ratio of the scales exceeds a critical value, and it requires fine-tuning of the parameters, including the mass. We also show that the exterior has no exponentially growing linear modes if the ratio is at least as large as a second critical value. Between the two values, an angular Laplacian instability extends outside the event horizon and modes of all sufficiently large multipoles grow, although all energy conditions hold there. In a spherical shell model, mass inflation does not occur at the tuned mass if the power-law tail of the ingoing radiation decays fast enough. However, a small mass perturbation at fixed charge restores the exponential growth.
\end{abstract}
\section{Introduction}\label{sec:intro}

The divergence of the curvature at the center of a Schwarzschild black hole shows that the classical description of gravity breaks down. In regular black holes such as the Bardeen, Hayward and Fan-Wang solutions, the central singularity is replaced by a nonsingular core \citep{Bardeen1968, Hayward:2005gi, Fan:2016hvf, Maeda:2021jdc, Mansour:2026rnc}. Static, spherically symmetric, asymptotically flat regular black holes with a nondegenerate event horizon also have an inner horizon \citep{Dymnikova:2001fb, Maeda:2021jdc, Carballo-Rubio:2022kad}. Whether such a regular black hole is a viable alternative to a singular one depends on the stability of the inner horizon and of the matter that supports the regular core.

Nonlinear electrodynamics provides a classical source for a wide class of regular black holes \citep{Bronnikov2001, Fan:2016hvf, RodriguesSilvaSiqueira2020, Canate:2022zst, Bokulic:2024reverse, Ezzaki:2025abg, Ezzaki:2026ncabg}. Ayón-Beato and García obtained the first exact solution of this kind \citep{Ayon-Beato:1998hmi}. It carries electric charge, but its Lagrangian is a multivalued function of the field invariant \citep{Bronnikov2001, Bokulic:2025brf}. More generally, in Einstein gravity, a static, spherically symmetric solution with nonzero electric charge cannot have a regular center if the Lagrangian is a single-valued function of this invariant and has the Maxwell weak-field limit \citep{Bronnikov2001}. We therefore consider purely magnetic solutions. In this class, the Bardeen metric was obtained as the field of a magnetic monopole \citep{Ayon-Beato:2000mjt}. Its Lagrangian does not reduce to Maxwell electrodynamics in the weak-field limit \citep{Bokulic:2025brf}, but other Lagrangians with this limit admit regular magnetic black holes \citep{Fan:2016hvf, Bokulic:2024reverse}. Although the magnetic field diverges at the center, its energy density can remain finite \citep{Bronnikov2001, Bronnikov:2022ofk}.

Even with a regular center, a black hole can be unstable at its inner horizon: if the surface gravity there is nonzero, perturbations are exponentially blueshifted. With both ingoing and outgoing radiation, the mass near the inner horizon typically grows exponentially. This instability, known as mass inflation, was first studied in charged black holes \citep{PhysRevLett.63.1663, Poisson:1990eh, Ori:1991zz} and also occurs in regular black holes \citep{Carballo-Rubio:2021bpr, Barcelo:2022gii, DiFilippo:2025InnerExtremal}. To avoid this growth, Carballo-Rubio et al. proposed regular black holes with vanishing surface gravity at the inner horizon and a nondegenerate event horizon. Examples include both static, spherically symmetric and rotating inner-extremal black holes \citep{Carballo-Rubio:2022kad, Franzin:2022wai, Feng:2026sra}. If a static black hole with a regular center has only an inner horizon and a nondegenerate event horizon, the metric function changes sign at both. Since the surface gravity vanishes at the inner horizon, the sign change there requires at least a triple zero of the metric function. If the inner horizon remains triple when the mass varies and if the perturbations decay or stay constant, the backreaction vanishes at late times to first order in the shell energies \citep{Carballo-Rubio:2022kad}.

In general the outcome at a degenerate inner horizon depends on the decay rate of the perturbations. In two-dimensional dilaton gravity, mass inflation occurs only for sufficiently slow decay of the ingoing radiation \citep{ChanMann1994, Cai1996}. For a triple horizon the threshold corresponds to an exterior mass that approaches its final value as \(v^{-3/2}\), where \(v\) is the advanced time. Perturbations can also grow more slowly than exponentially. For example, power-law amplification was found for colliding shells near a triple horizon in a fixed polymerized vacuum theory \citep{Liu:2026ltw}. Similarly, for sufficiently slowly decaying fluxes near a double inner horizon, the effective mass exhibits algebraic or logarithmic growth \citep{Toktarbay2026Suppression}.

Whether the inner horizon can remain triple when the mass varies depends on the model, because a triple inner horizon requires fine-tuning \citep{HaleEtAl2026} and the mass may be one of the tuned parameters. The mass remains free in the family of geometries constructed without specifying the field equations \citep{Carballo-Rubio:2022kad}. In contrast, a triple inner horizon fixes the mass and also constrains the couplings in four-dimensional polymerized vacuum solutions \citep{Liu:2026ltw} and in the five-dimensional vacuum solutions of \citep{DiFilippo:2025InnerExtremal}. With an electromagnetic field the charge is another parameter. For example, in Einstein gravity coupled to nonlinear electrodynamics, electrically charged black holes with a triple inner horizon and a separate event horizon have been obtained, but with a central singularity \citep{Gao:2025plm}.

For regular black holes in nonlinear electrodynamics it also matters whether the theory is held fixed. If the Lagrangian is reconstructed from a given metric, as in the two-scale model of \citep{Ovgun2026TwoScale}, black holes of different mass or charge are in general solutions of different theories. To follow a black hole as its mass changes, we fix the Lagrangian first. In a given theory regularity requires the ADM mass to be equal to the energy of the magnetic field, so the charge determines the mass \citep{Bronnikov2001, Bokulic:2025brf}. The charge is then the only parameter that can be tuned to obtain a triple horizon. If a black hole with the tuned mass accretes neutral radiation, its mass changes but its charge does not, and the inner horizon is no longer triple. The inner horizon likewise ceases to be triple in polymerized vacuum gravity when the theory is held fixed \citep{Liu:2026ltw}.

Since the regular Bardeen, Hayward and Fan-Wang black holes have at most double horizons (Section~\ref{sec:horizons}), we consider a positively weighted sum of two Fan-Wang Lagrangians that differ in their length scale and depend on the same magnetic field. This sum has a Maxwell weak-field limit and stays finite for strong fields. The question is then for which scales and weights a suitable charge gives a triple inner horizon and a separate event horizon.

The exterior must also be stable against perturbations of the electromagnetic field. For a Lagrangian depending only on the field invariant \(\mathcal{F}\), one polarization follows the null geodesics of the spacetime metric and the other those of an effective metric \citep{Schellstede:2016zue, Murk:2024nod}. Near a regular magnetic center the squared angular propagation speed of the second polarization is negative, leading to an angular Laplacian instability, in which modes with larger multipole number grow faster \citep{DeFeliceTsujikawa2025}. A negative squared speed also rules out causal propagation. In Einstein gravity, a globally causal theory of nonlinear electrodynamics with a weak-field expansion about the Maxwell limit cannot support a static, spherically symmetric regular charged black hole \citep{RussoTownsend2026}. Our Lagrangian has the Maxwell limit but is nonanalytic at zero field because its weak-field expansion contains fractional powers of \(\mathcal{F}\). In our solutions, the acausal region near the center \citep{Bronnikov:2022ofk} lies inside the triple inner horizon. With two scales the squared speed can become negative again at larger radii, and we have to determine whether this second region reaches the exterior.

The linear stability of the exterior also involves gravitational perturbations, which are coupled to the electromagnetic ones for multipole numbers \(\ell\geq2\) \citep{Chaverra:2016ttw, NomuraYoshida2022, Pradhan2026Coupled}. Sufficient conditions on the Lagrangian for the linear stability of magnetic black holes have been derived \citep{Moreno:2002gg, Chaverra:2016ttw, Nomura:2020tpc}. When these conditions fail the existence of a growing mode has to be shown separately. For electrically charged black holes, growing modes exist for sufficiently large \(\ell\) if the squared angular propagation speed is negative somewhere outside the event horizon \citep{Moreno:2002gg}. This argument also applies to magnetic black holes through the \(FP\) duality, which relates electric and magnetic solutions of different theories \citep{Bronnikov2001, Chaverra:2016ttw}. The growth rate of these modes is determined by the full radial problem, with boundary conditions at the event horizon and infinity.

In this paper we investigate whether a regular black hole in one fixed theory of nonlinear electrodynamics can have both a triple inner horizon and a stable exterior, and whether this prevents mass inflation. We first show that the weights and the charge can be tuned to give a triple inner horizon and a simple event horizon whenever the ratio \(\sigma\) of the two length scales is greater than a critical value \(\sigma_{\mathrm{c}}\). We then show that the exterior of these black holes has no exponentially growing modes if \(\sigma\) is at least \(\sigma_\star\), which is larger than \(\sigma_{\mathrm{c}}\). Between the two values the second unstable region extends outside the event horizon, so growing modes exist for sufficiently large \(\ell\) \citep{Moreno:2002gg}. We find that the largest growth rate at each \(\ell\) becomes proportional to \(\ell\) at large \(\ell\). Thus, without a short-wavelength cutoff the linearized initial-value problem is ill-posed in this range of \(\sigma\) \citep{Reall:2014pwa}.

Finally, we study mass inflation for a spherical outgoing null shell that crosses ingoing radiation with a power-law tail \citep{Ori:1991zz}. The jump of the Misner-Sharp mass across the shell remains bounded if the final mass has the tuned value and the exterior mass approaches it faster than \(v^{-3/2}\), as in two dimensions. However, a small mass perturbation at fixed charge and couplings makes the center singular and turns the triple horizon into a simple one. The mass jump then grows exponentially. We find the growth rate and, for tails that decay faster than the threshold, the time at which the growth sets in. This time becomes arbitrarily late as the perturbation goes to zero.

The paper is organized as follows. We construct the magnetic solutions in Section~\ref{sec:magnetic} and classify their horizons in Section~\ref{sec:horizons}. We then study the energy conditions and electromagnetic propagation in Section~\ref{sec:admissibility}, exterior stability in Section~\ref{sec:stability} and mass inflation in Section~\ref{sec:inflation}. We conclude in Section~\ref{sec:conclusion}. Appendix \ref{sec:crossing} shows that the instability boundary crosses the event horizon only once as \(\sigma\) varies, and Appendix \ref{sec:potentials} gives the type II potentials. Throughout this paper, we use geometrized units \(G=c=1\) and metric signature \((-,+,+,+)\).

\section{Regular magnetic black holes in nonlinear electrodynamics}\label{sec:magnetic}

\subsection{Field equations and magnetic solutions}\label{field-equations-and-magnetic-solutions}

To distinguish between the parameters of the theory and those of the solution, we keep the Lagrangian fixed and consider all its static, spherically symmetric magnetic solutions, as in \citep{Chaverra:2016ttw}.

The action for Einstein gravity coupled to nonlinear electrodynamics is \citep{Bronnikov:2022ofk, Toshmatov2018}
\begin{equation}\protect\phantomsection\label{eq:magnetic-action}{
S=\frac{1}{16\pi}\int \mathrm{d}^4x\,\sqrt{-g}\,\bigl[R-\mathcal{L}(\mathcal{F})\bigr],
}\end{equation}
where \(R\) is the Ricci scalar, \(g\) is the determinant of the metric \(g_{\mu\nu}\), and the Lagrangian \(\mathcal{L}\) is a function of the invariant \(\mathcal{F}=F_{\mu\nu}F^{\mu\nu}\) of the electromagnetic field strength \(F_{\mu\nu}\).

Varying the action with respect to the metric and the electromagnetic potential gives the field equations \citep{Toshmatov2018}:
\begin{equation}\protect\phantomsection\label{eq:magnetic-field-equations}{
\begin{aligned}
G_{\mu\nu}&=T_{\mu\nu},\\
\nabla_{\mu}\bigl(\mathcal{L}_{\mathcal{F}}F^{\mu\nu}\bigr)&=0,\\
T_{\mu\nu}&=2\left(\mathcal{L}_{\mathcal{F}}F_{\mu}{}^{\alpha}F_{\nu\alpha}-\frac{1}{4}g_{\mu\nu}\mathcal{L}\right),
\end{aligned}
}\end{equation}
where \(G_{\mu\nu}\) is the Einstein tensor and \(\mathcal{L}_{\mathcal{F}}=\partial\mathcal{L}/\partial\mathcal{F}\). In addition, the field strength satisfies the Bianchi identity \(\nabla_{[\mu}F_{\nu\alpha]}=0\). Maxwell theory is recovered for \(\mathcal{L}=\mathcal{F}\).

We consider static, spherically symmetric solutions with a purely magnetic field, since an electrically charged solution cannot have a regular center if the Lagrangian \(\mathcal{L}(\mathcal{F})\) is single-valued and has the Maxwell limit \citep{Bronnikov2001}. The only independent nonzero component of the field strength is then \(F_{\theta\phi}\), which spherical symmetry requires to be proportional to \(\sin\theta\). For such a field \(T^t{}_t=T^r{}_r\), so the Einstein equations imply that the product \(g_{tt}g_{rr}\) is constant when the areal radius \(r\) is used as a coordinate. This constant can be set to \(-1\) by rescaling \(t\), and the metric takes the form \citep{Bokulic:2024reverse}
\begin{equation}\protect\phantomsection\label{eq:magnetic-metric}{
\mathrm{d}s^2=-f(r)\,\mathrm{d}t^2+\frac{\mathrm{d}r^2}{f(r)}
+r^2\bigl(\mathrm{d}\theta^2+\sin^2\theta\,\mathrm{d}\phi^2\bigr).
}\end{equation}

The Bianchi identity gives \(\partial_r F_{\theta\phi}=0\) for \(r>0\), so the magnetic flux through a sphere of constant \(r\) does not depend on its radius \citep{Canate:2020kla}. Defining the magnetic charge \(Q_m\) as the outward flux divided by \(4\pi\), we have \citep{Canate:2022zst, Toshmatov2018}
\begin{equation}\protect\phantomsection\label{eq:magnetic-flux}{
F_{\theta\phi}=Q_m\sin\theta.
}\end{equation}
Since \(F^{\theta\phi}=Q_m/(r^4\sin\theta)\), the electromagnetic invariant is
\begin{equation}\protect\phantomsection\label{eq:magnetic-invariant}{
\mathcal{F}=2F_{\theta\phi}F^{\theta\phi}=\frac{2Q_m^2}{r^4}.
}\end{equation}

The magnetic field also satisfies the generalized Maxwell equation, which can be written as \(\partial_\mu(\sqrt{-g}\,\mathcal{L}_{\mathcal{F}}F^{\mu\nu})=0\) \citep{Canate:2022zst}. With \(\sqrt{-g}=r^2\sin\theta\), the only nonzero components of \(\sqrt{-g}\,\mathcal{L}_{\mathcal{F}}F^{\mu\nu}\) are \(\pm Q_m\mathcal{L}_{\mathcal{F}}/r^2\), which depend only on \(r\), whereas the equation contains only their angular derivatives. Thus, the magnetic field above is a solution for any smooth \(\mathcal{L}(\mathcal{F})\), and only the metric function \(f(r)\) remains to be determined.

To solve the Einstein equations we write \(f(r)\) in terms of the Misner-Sharp mass \(m(r)\) \citep{Misner:1964je, Ovalle2023},
\begin{equation}\protect\phantomsection\label{eq:magnetic-mass}{
f(r)=1-\frac{2m(r)}{r}.
}\end{equation}
The time and radial components then reduce to the single first-order equation
\begin{equation}\protect\phantomsection\label{eq:magnetic-mass-gradient}{
\mathcal{L}\bigl(\mathcal{F}(r)\bigr)=\frac{4m'(r)}{r^2},
}\end{equation}
where a prime denotes the derivative with respect to \(r\). The angular components are automatically satisfied. Differentiating Equation~\ref{eq:magnetic-mass-gradient} at fixed \(Q_m\) and using \(\mathcal{F}'=-4\mathcal{F}/r\), we obtain
\begin{equation}\protect\phantomsection\label{eq:magnetic-angular}{
-\frac{m''(r)}{r}=\mathcal{F}\mathcal{L}_{\mathcal{F}}-\frac{1}{2}\mathcal{L},
}\end{equation}
which is the angular Einstein equation in mixed components. In terms of the energy density of the magnetic field, \(\rho=-T^t{}_t/(8\pi)=\mathcal{L}/(16\pi)\), Equation~\ref{eq:magnetic-mass-gradient} becomes \(m'=4\pi r^2\rho\).

Since Equation~\ref{eq:magnetic-mass-gradient} is of first order, the Lagrangian and the magnetic charge determine the mass function up to an additive constant. When the integral converges at the center, the solution is \citep{Bronnikov2001}
\begin{equation}\protect\phantomsection\label{eq:magnetic-mass-integral}{
m(r)=M+\frac{1}{4}\int_0^r \xi^2\mathcal{L}\!\left(\frac{2Q_m^2}{\xi^4}\right)\,\mathrm{d}\xi.
}\end{equation}
The constant \(M\) is the value of the mass function at the center. It is a parameter of the solution and does not appear in the Lagrangian. For an asymptotically flat solution the ADM mass \(M_{\mathrm{ADM}}\) is the limit of \(m(r)\) at spatial infinity and differs from \(M\) by the contribution of the magnetic field. In Maxwell theory with \(Q_m\ne0\) the integral diverges at the center, so the mass can be specified at infinity instead, which gives the Reissner-Nordström solution \(m(r)=M_{\mathrm{ADM}}-Q_m^2/(2r)\).

\subsection{Two-scale nonlinear electrodynamics}\label{two-scale-nonlinear-electrodynamics}

The Lagrangian should reduce to Maxwell theory for weak fields and stay finite for strong fields, so that the energy density is bounded at the center. We start from the Lagrangian of Case 3 of Fan and Wang \citep{Fan:2016hvf}. In the weak-field limit it behaves as \(4\mu\mathcal{F}\), where \(\mu>0\) is a dimensionless constant. Dividing this Lagrangian by \(4\mu\), we obtain
\begin{equation}\protect\phantomsection\label{eq:magnetic-baseline}{
\mathcal{L}(\mathcal{F})=\frac{\mathcal{F}}{\bigl[1+(\alpha\mathcal{F})^{1/4}\bigr]^{\mu+1}},
}\end{equation}
where the coupling \(\alpha>0\) has dimensions of length squared.

With this normalization \(\mathcal{L}/\mathcal{F}\to1\) as \(\mathcal{F}\to0^+\), and for strong fields \(\alpha\mathcal{L}\sim(\alpha\mathcal{F})^{(3-\mu)/4}\). The solutions with \(M=0\) and \(Q_m\ne0\) have finite curvature at the center for all \(\mu\geq3\) \citep{Fan:2016hvf}. We take \(\mu=3\), the only value for which \(\mathcal{L}\) has a finite nonzero limit, \(1/\alpha\), as \(\mathcal{F}\to\infty\). However, the regular solutions of this one-scale model have horizons that are at most double, as we show in Section~\ref{sec:horizons}. We therefore introduce a second scale.

The simplest extension that keeps both limits is a sum of two such terms with positive weights. We take \(\mu=3\) in both terms, couplings \(0<\alpha_1<\alpha_2\), and dimensionless weights \(w_1,w_2>0\) with \(w_1+w_2=1\),
\begin{equation}\protect\phantomsection\label{eq:magnetic-mixture}{
\mathcal{L}(\mathcal{F})=\sum_{i=1}^{2}\frac{w_i\mathcal{F}}{\bigl[1+(\alpha_i\mathcal{F})^{1/4}\bigr]^4}.
}\end{equation}
Both terms depend on the same invariant \(\mathcal{F}\), so there is a single magnetic field with a single charge.

Because the weights add up to one, \(\mathcal{L}/\mathcal{F}\to1\) as \(\mathcal{F}\to0^+\) and the theory has the Maxwell limit. In the strong-field limit the Lagrangian tends to the finite positive value \(w_1/\alpha_1+w_2/\alpha_2\). On the other hand, in the mixture of \citep{Fathi2026Causal} the magnetic field energy is finite but the Lagrangian diverges and the center is singular.

A theory is specified by the couplings and weights, which we hold fixed when we vary the magnetic charge \(Q_m\) and the integration constant \(M\). The one-scale model is recovered for equal couplings or when either weight tends to zero.

On the magnetic solution each coupling defines a characteristic length \(a_i=(2\alpha_i Q_m^2)^{1/4}\) for \(Q_m\ne0\), so that \((\alpha_i\mathcal{F})^{1/4}=a_i/r\). The term with coupling \(\alpha_i\) is thus close to its Maxwell form for \(r\gg a_i\) and to its strong-field limit for \(r\ll a_i\). Substituting Equation~\ref{eq:magnetic-mixture} into Equation~\ref{eq:magnetic-mass-gradient}, we find
\begin{equation}\protect\phantomsection\label{eq:magnetic-mixture-gradient}{
m'(r)=\frac{Q_m^2}{2}\sum_{i=1}^{2}\frac{w_i r^2}{(r+a_i)^4}.
}\end{equation}
The right-hand side vanishes as \(r^2\) at the center, so the integral in Equation~\ref{eq:magnetic-mass-integral} converges and gives
\begin{equation}\protect\phantomsection\label{eq:magnetic-mixture-mass}{
m(r)=M+\sum_{i=1}^{2}\frac{w_i Q_m^2}{6a_i}\frac{r^3}{(r+a_i)^3}.
}\end{equation}

As \(r\to\infty\) each factor \(r/(r+a_i)\) tends to unity. The integral term in Equation~\ref{eq:magnetic-mass-integral} then becomes the total magnetic field energy \(M_{\mathrm{em}}\), and we have
\begin{equation}\protect\phantomsection\label{eq:magnetic-energy}{
\begin{aligned}
M_{\mathrm{em}}&=\frac{|Q_m|^{3/2}}{6}\sum_{i=1}^{2}\frac{w_i}{(2\alpha_i)^{1/4}},\\
M_{\mathrm{ADM}}&=M+M_{\mathrm{em}}.
\end{aligned}
}\end{equation}
That is, the ADM mass is the sum of the Schwarzschild mass \(M\) and the field energy. The latter is fixed by the magnetic charge and the parameters of the theory, whereas \(M\) can be chosen freely. The same integration constant is used in \citep{Fan:2016hvf}, while in \citep{Toshmatov2018} the ADM mass is specified and the field energy is subtracted. For \(Q_m=0\) the Lagrangian vanishes and the solution is the Schwarzschild metric with \(M_{\mathrm{ADM}}=M\).

\subsection{Regularity and asymptotic behavior}\label{regularity-and-asymptotic-behavior}

In an orthonormal frame the angular component of the Riemann tensor is proportional to \(m(r)/r^3\) \citep{Bronnikov:2022ofk}. A regular center therefore requires the mass function to vanish at least as fast as \(r^3\). For \(Q_m\ne0\) and \(r\ll a_1\), Equation~\ref{eq:magnetic-mixture-mass} gives
\begin{equation}\protect\phantomsection\label{eq:magnetic-central-expansion}{
\begin{aligned}
m(r)&=M+\frac{r^3}{12}\sum_{i=1}^2\frac{w_i}{\alpha_i}+O(r^4),\\
f(r)&=1-\frac{2M}{r}-\frac{r^2}{6}\sum_{i=1}^2\frac{w_i}{\alpha_i}+O(r^3),
\end{aligned}
}\end{equation}
where we have used \(a_i^4=2\alpha_iQ_m^2\). If \(M\ne0\), the Kretschmann scalar diverges as \(48M^2/r^6\). If \(M=0\), the mass function vanishes as \(r^3\). The quantities \(m/r^3\), \(m'/r^2\) and \(m''/r\) then have finite limits, and so do the polynomial invariants of the Riemann tensor \citep{Fan:2016hvf}. The stress-energy tensor remains bounded even though the electromagnetic invariant diverges. Hence, the regular solutions with nonzero charge are those with \(M=0\), for which the ADM mass is entirely of electromagnetic origin, \(M_{\mathrm{ADM}}=M_{\mathrm{em}}\) \citep{Bronnikov2001}.

By Equation~\ref{eq:magnetic-energy} the ADM mass of a regular solution in a given theory is proportional to \(|Q_m|^{3/2}\), as is general for regular purely magnetic solutions \citep{Bokulic:2025brf}. This means that the mass and the charge of a regular solution are not independent, and that in a given theory only \(|Q_m|\) can be varied to impose a condition on the horizons, such as inner extremality.

The regular solutions have a de Sitter core, with an effective cosmological constant equal to half the strong-field limit of \(\mathcal{L}\) \citep{Bronnikov2001},
\begin{equation}\protect\phantomsection\label{eq:magnetic-core}{
\Lambda_{\mathrm{eff}}=\frac{1}{2}\sum_{i=1}^2\frac{w_i}{\alpha_i}>0.
}\end{equation}
The central curvature is therefore the same for all regular solutions of a given theory with nonzero charge. The charge instead determines the size of the de Sitter core, since the expansion in Equation~\ref{eq:magnetic-central-expansion} holds for \(r\ll a_1\propto|Q_m|^{1/2}\). This core shrinks to zero as \(Q_m\to0\), and for \(Q_m=0\) the regular solution is Minkowski spacetime.

The invariants considered above contain at most second derivatives of the metric. Invariants with more derivatives can still diverge at the center if the metric function contains odd powers of \(r\) \citep{Antonelli2025Origin}. The first such power appears in the next term of the expansion,
\begin{equation}\protect\phantomsection\label{eq:admissibility-smoothness}{
\begin{aligned}
f(r)&=1-\frac{\Lambda_{\mathrm{eff}}}{3}r^2+c_3r^3+O(r^4),\\
c_3&=\frac{1}{2}\sum_{i=1}^2\frac{w_i}{\alpha_i a_i}>0.
\end{aligned}
}\end{equation}

To find the degree of differentiability we use spatial Cartesian coordinates \(\mathbf{X}\) with \(r=|\mathbf{X}|\), in which the spatial line element differs from the flat one by \((f^{-1}-1)(\mathbf{X}\cdot\mathrm{d}\mathbf{X})^2/r^2\). The term in \(r^2\) contributes polynomials to the metric components, and the term in \(r^3\) contributes functions of degree three whose second derivatives vanish at the center, so the metric is \(C^2\). It is not \(C^3\), since the Ricci scalar \(R=4\Lambda_{\mathrm{eff}}-20c_3 r+O(r^2)\) has a cusp along any diameter through the center. As a result \(\Box R=\nabla_\mu\nabla^\mu R\simeq-40c_3/r\) diverges there, although all polynomial invariants of the Riemann tensor are finite \citep{Antonelli2025Origin}.

Far from the center the field is weak and the Lagrangian can be expanded as
\begin{equation}\protect\phantomsection\label{eq:magnetic-weak-field}{
\mathcal{L}(\mathcal{F})=\mathcal{F}-4\mathcal{F}^{5/4}\sum_{i=1}^2 w_i\alpha_i^{1/4}+O(\mathcal{F}^{3/2}).
}\end{equation}
The leading correction to Maxwell theory is a fractional power of the invariant, so the Lagrangian is not analytic at \(\mathcal{F}=0\). As \(\mathcal{F}\to0^+\) the first derivative \(\mathcal{L}_{\mathcal{F}}\) tends to unity, but the second derivative diverges to negative infinity. A correction of the same order occurs in the two-scale model of \citep{Ovgun2026TwoScale}.

For \(r\gg a_2\) the mass function in Equation~\ref{eq:magnetic-mixture-mass} can be expanded in powers of \(a_i/r\). Using Equation~\ref{eq:magnetic-energy}, we obtain
\begin{equation}\protect\phantomsection\label{eq:magnetic-asymptotics}{
f(r)=1-\frac{2M_{\mathrm{ADM}}}{r}+\frac{Q_m^2}{r^2}-\frac{2Q_m^2}{r^3}\sum_{i=1}^2 w_i a_i+O(r^{-4}).
}\end{equation}
The spacetime is asymptotically flat and agrees through order \(r^{-2}\) with the Reissner-Nordström metric of the same ADM mass and magnetic charge.

To study the horizons, it is convenient to measure the areal radius in units of \(a_1\). On the regular branch we define
\begin{equation}\protect\phantomsection\label{eq:magnetic-variables}{
\begin{aligned}
x&=\frac{r}{a_1},\\
\sigma&=\frac{a_2}{a_1}=\left(\frac{\alpha_2}{\alpha_1}\right)^{1/4},\\
q&=\frac{Q_m^2}{a_1^2}=\frac{|Q_m|}{\sqrt{2\alpha_1}}.
\end{aligned}
}\end{equation}
Both lengths \(a_i\) are proportional to \(|Q_m|^{1/2}\), so the scale ratio \(\sigma>1\) depends only on the couplings. The weights are also fixed by the theory. The variable \(q\) is proportional to \(|Q_m|\), and \(a_1\) sets the length scale of the solution.

In these variables the metric function of the regular solutions is
\begin{equation}\protect\phantomsection\label{eq:magnetic-scaled-metric}{
f(a_1x)=1-\frac{qx^2}{3}\left[\frac{w_1}{(x+1)^3}+\frac{w_2}{\sigma(x+\sigma)^3}\right].
}\end{equation}
Thus, in a given theory the number and multiplicity of the horizons depend only on \(q\).

\section{Horizon structure and inner extremality}\label{sec:horizons}

\subsection{Conditions for degenerate horizons}\label{conditions-for-degenerate-horizons}

In this section we determine which two-scale theories have a regular black hole with a triple inner horizon and a separate, simple event horizon. We find that such a solution exists for every scale ratio above a critical value, if the weights and the magnetic charge are tuned.

In ingoing Eddington-Finkelstein coordinates the horizons of Equation~\ref{eq:magnetic-metric} are the positive zeros of \(f(r)\). Since \(f\) is analytic for \(r>0\), the multiplicity of a zero is the order of the first nonvanishing derivative there, and \(f\) changes sign only at zeros of odd multiplicity.

This limits the possible degenerate inner horizons. On the regular branch \(f\) tends to unity both at the center and at spatial infinity. If the event horizon \(r_+\) is a simple zero, \(f\) is negative just inside it and has to change sign again before the center is reached. If \(f\) changes sign at an inner horizon with zero surface gravity, the horizon must therefore be at least a triple zero \citep{Carballo-Rubio:2022kad}. We consider the lowest-order case, in which the two horizons at \(0<r_-<r_+\) satisfy
\begin{equation}\protect\phantomsection\label{eq:horizons-inner-extremal}{
\begin{aligned}
f(r_-)&=f'(r_-)=f''(r_-)=0,\quad f'''(r_-)<0,\\
f(r_+)&=0,\quad f'(r_+)>0.
\end{aligned}
}\end{equation}

The multiplicity also determines how outgoing radial null geodesics between the horizons approach the inner horizon \citep{Carballo-Rubio:2022kad}. In terms of the advanced time \(v\) they satisfy \(\mathrm{d}r/\mathrm{d}v=f/2\). Near a triple zero \(f(r)\sim f'''(r_-)(r-r_-)^3/6\), and integration gives \(r-r_-\sim[6/(|f'''(r_-)|v)]^{1/2}\) as \(v\to\infty\). A power law thus replaces the exponential approach to a simple inner horizon that underlies the usual blueshift instability.

The horizon conditions in Equation~\ref{eq:horizons-inner-extremal} can be written in terms of the energy density \(\rho\) of the magnetic field. Since \(m'=4\pi r^2\rho\), we have \((rf)'=1-8\pi r^2\rho\). For a density that is twice continuously differentiable near \(r_0>0\), a triple horizon at \(r_0\) requires \(rf\) and its first two derivatives to vanish there, while the third derivative does not. This is equivalent to
\begin{equation}\protect\phantomsection\label{eq:horizons-density}{
\begin{aligned}
m(r_0)&=\frac{r_0}{2},\\
\rho(r_0)&=\frac{1}{8\pi r_0^2},\\
\rho'(r_0)&=-\frac{1}{4\pi r_0^3},\\
\rho''(r_0)&\ne\frac{3}{4\pi r_0^4}.
\end{aligned}
}\end{equation}

The sign of \(f'''(r_0)\) determines the direction in which \(f\) crosses zero. Since \(r_0f'''(r_0)=-8\pi(r^2\rho)''|_{r_0}\), the metric function changes from positive to negative with increasing \(r\) if \(\rho''(r_0)>3/(4\pi r_0^4)\). In this case \(r^2\rho\) has a nondegenerate local minimum at \(r_0\), with the value \(1/(8\pi)\), while with the opposite inequality it has a local maximum and \(f\) changes from negative to positive.

For the regular solutions considered here \(r^2\rho\) vanishes at the center and at infinity, so a minimum at a triple inner horizon must lie between two maxima. However, the minimum alone is not sufficient, because the first condition in Equation~\ref{eq:horizons-density} fixes the mass inside \(r_0\). On the regular branch this mass depends on the density at all \(0<r<r_0\) through Equation~\ref{eq:magnetic-mass-integral}.

Many regular black holes cannot satisfy these conditions. The regular Bardeen, Hayward and Fan-Wang mass functions have the common form \citep{Fan:2016hvf, Maeda:2021jdc}
\begin{equation}\protect\phantomsection\label{eq:horizons-one-scale}{
m(r)=\frac{M_{\mathrm{ADM}}r^3}{(r^n+b^n)^{3/n}},
}\end{equation}
where \(M_{\mathrm{ADM}}>0\), \(b>0\) is a length and \(n=2,3,1\), respectively. In the Hayward case the mass factor in the denominator has been absorbed into \(b^3\). The case \(n=1\) is the regular branch of Equation~\ref{eq:magnetic-baseline} with \(\mu=3\). For Equation~\ref{eq:horizons-one-scale}, the logarithmic derivative of \(2m/r\) is \((2b^n-r^n)/[r(r^n+b^n)]\) and has a single positive zero, which is simple. Therefore \(2m/r\) has one nondegenerate maximum, and a horizon, where \(2m/r=1\), is at most double. This agrees with the known result that the outer and inner horizons of each of these metrics merge at a single radius \citep{Maeda:2021jdc}. More generally, the regular one-scale solutions of \citep{Fan:2016hvf} have \(m\propto r^\mu/(r^n+b^n)^{\mu/n}\) with \(\mu\geq3\) and \(n>0\). The logarithmic derivative of \(2m/r\) is then \([(\mu-1)b^n-r^n]/[r(r^n+b^n)]\), so their horizons are also at most double.

A second scale can remove this restriction. In the two-scale model each contribution to \(r^2\rho\) is proportional to \(r^2/(r+a_i)^4\) and has its maximum at \(r=a_i\). If the scales are sufficiently different and the weights suitable, the sum has two maxima with a minimum between them. On the inner-extremal branch this minimum is located at \(r_-\), as follows from the signs of the tangential pressure in Section~\ref{sec:admissibility}.

\begin{figure}
\centering
\includegraphics[keepaspectratio,alt={Profiles of 8 pi r squared rho and 2 m over r for the extremal Fan-Wang solution with b equals a sub 1 (left) and the inner-extremal two-scale solution at sigma equals 20 (right). Circles denote horizons, where 2 m over r equals 1 (gray line).}]{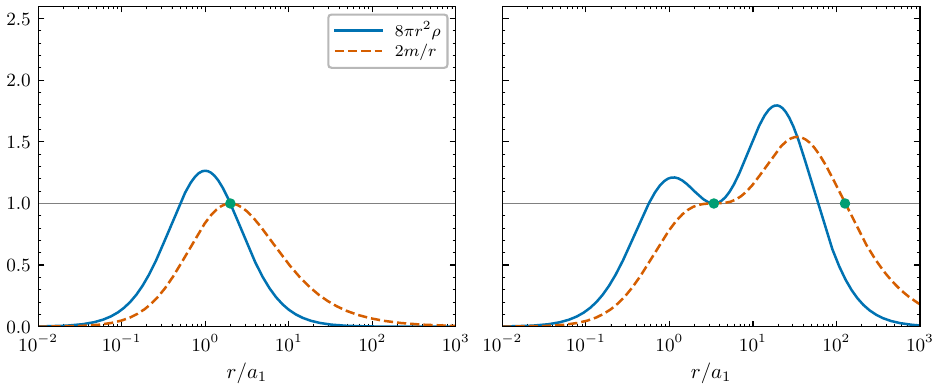}
\caption{Profiles of \(8\pi r^2\rho\) and \(2m/r\) for the extremal Fan-Wang solution with \(b=a_1\) (left) and the inner-extremal two-scale solution at \(\sigma=20\) (right). Circles denote horizons, where \(2m/r=1\) (gray line).}\label{fig:horizon-profiles}
\end{figure}

The two cases are compared in Figure~\ref{fig:horizon-profiles}. For the extremal one-scale solution \(2m/r\) reaches unity at its maximum, where \(8\pi r^2\rho\) decreases through unity, so the horizon is double and \(f\) does not change sign. For the two-scale solution \(8\pi r^2\rho\) has a local minimum of unity at the inner horizon, where \(2m/r\) has a stationary inflection point and \(f\) changes sign at a triple horizon. The event horizon at larger radius is simple.

\subsection{Classification of horizons}\label{classification-of-horizons}

We now determine the number of horizons of the regular solutions as the weights and the magnetic charge vary. To do this, we separate the overall amplitude in Equation~\ref{eq:magnetic-scaled-metric} from the shape of the profile,
\begin{equation}\protect\phantomsection\label{eq:horizons-profile}{
\begin{aligned}
A&=\frac{qw_1}{3},\\
B&=\frac{qw_2}{3\sigma},\\
H(x)&=\frac{x^2}{(x+1)^3}+\frac{B}{A}\frac{x^2}{(x+\sigma)^3},\\
f(a_1x)&=1-AH(x).
\end{aligned}
}\end{equation}
The amplitudes \(A\) and \(B\) are twice the contributions of the two terms to the ADM mass in units of \(a_1\), so that \(A+B=2M_{\mathrm{ADM}}/a_1=2M_{\mathrm{em}}/a_1\) on the regular branch.

The horizons are the intersections of \(H(x)\) with a horizontal line of height \(1/A\). In a given theory the profile \(H\) is fixed and increasing the charge magnitude lowers the line, so the number of horizons follows from the maxima and minima of \(H\). The profile increases for \(0<x\leq2\) and decreases for \(x\geq2\sigma\). Between these values, we write
\begin{equation}\protect\phantomsection\label{eq:horizons-stationary}{
\begin{aligned}
W(x)&=\frac{(x-2)(x+\sigma)^4}{(2\sigma-x)(x+1)^4},\\
\frac{\mathrm{d}f(a_1x)}{\mathrm{d}x}&=\frac{Ax(2\sigma-x)}{(x+\sigma)^4}\left[W(x)-\frac{B}{A}\right],
\end{aligned}
}\end{equation}
so the stationary points of \(H\) are the solutions of \(W(x)=B/A\) in \(2<x<2\sigma\).

The function \(W\) grows from zero to infinity on this interval, but not always monotonically. The sign of its derivative is that of a quadratic polynomial,
\begin{equation}\protect\phantomsection\label{eq:horizons-turns}{
\begin{aligned}
D(x)&=x^2-(1+\sigma)x+3\sigma,\\
\frac{\mathrm{d}W}{\mathrm{d}x}&=\frac{6(\sigma-1)(x+\sigma)^3D(x)}{(2\sigma-x)^2(x+1)^5}.
\end{aligned}
}\end{equation}
The discriminant of \(D\) is \(\sigma^2-10\sigma+1\), which for \(\sigma>1\) vanishes at the critical scale ratio
\begin{equation}\protect\phantomsection\label{eq:horizons-critical}{
\sigma_{\mathrm{c}}=5+2\sqrt{6}.
}\end{equation}

For \(1<\sigma\leq\sigma_{\mathrm{c}}\) the function \(W\) is increasing and \(H\) has a single maximum. For \(\sigma>\sigma_{\mathrm{c}}\) the two zeros of \(D\) lie between \(2\) and \(2\sigma\), because \(D\) is positive at both ends of the interval and its vertex lies inside. The function \(W\) then has a local maximum at the smaller zero and a local minimum at the larger one. If \(B/A\) lies between these two extremal values, \(H\) has two maxima separated by a minimum, whereas if it is equal to one of them, a maximum and the minimum merge into a stationary inflection point. For all other ratios \(H\) has a single maximum.

The number of horizons can now be read off. The profile vanishes at the center and at infinity. Consider first a line that avoids all stationary points. When \(H\) has a single maximum, there are two simple horizons if the line is below the maximum and none if it is above. When \(H\) has two maxima, a line above the minimum and below both gives four simple horizons, and a line below the minimum gives two. A line between the heights of the two maxima gives two simple horizons, and a line above both gives none.

The solutions with four horizons violate the two-horizon bound proposed by Dymnikova \citep{Dymnikova:2001fb}, which assumes that the tangential pressure changes sign at most once. Here the tangential pressure can change sign three times even though the density decreases and the dominant energy condition holds throughout the regular branch (Section~\ref{sec:admissibility}).

The regions with different numbers of horizons are separated by solutions with degenerate horizons, for which \(AH(x)=1\) and \(W(x)=B/A\). Solving these equations for the amplitudes, we obtain
\begin{equation}\protect\phantomsection\label{eq:horizons-boundary}{
\begin{aligned}
A&=\frac{(2\sigma-x)(x+1)^4}{3x^3(\sigma-1)},\\
B&=\frac{(x-2)(x+\sigma)^4}{3x^3(\sigma-1)},
\end{aligned}
}\end{equation}
where \(2<x<2\sigma\) is the position of the degenerate horizon.

\begin{figure}
\centering
\includegraphics[keepaspectratio,alt={Number of horizons in each region at sigma equals 12. On the solid black curve the only horizon is double. On the dashed blue curves a double horizon accompanies two simple ones. At their intersection there are two double horizons. The filled circle corresponds to the triple inner horizon and the open square to the triple event horizon.}]{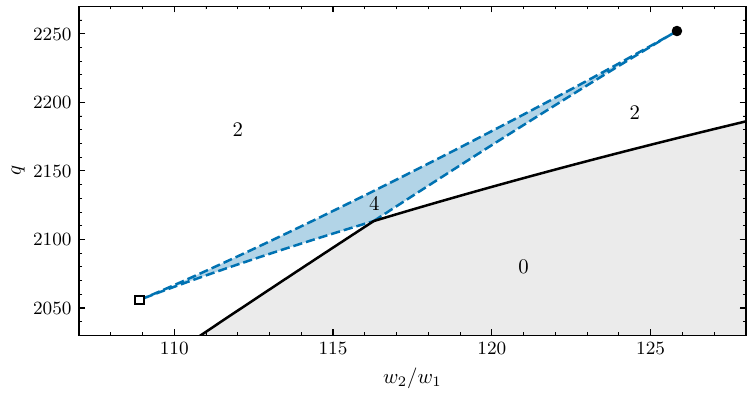}
\caption{Number of horizons in each region at \(\sigma=12\). On the solid black curve the only horizon is double. On the dashed blue curves a double horizon accompanies two simple ones. At their intersection there are two double horizons. The filled circle corresponds to the triple inner horizon and the open square to the triple event horizon.}\label{fig:horizon-boundaries}
\end{figure}

At a nondegenerate maximum of \(H\) two simple horizons merge into a double one. If this is the higher maximum, there is no other horizon, whereas if it is the lower one, two simple horizons remain on either side of the higher maximum. At the intervening minimum the double horizon lies between two simple ones. In Figure~\ref{fig:horizon-boundaries} the first case corresponds to the black curve and the other two to the blue curves, which enclose the region with four horizons. At two corners of this region a horizon is triple.

At the third corner, where the black and blue curves meet, the two maxima of \(H\) have equal heights and there are two double horizons. Increasing \(q\) through this point at a fixed ratio of the weights produces two pairs of simple horizons at once.

The region with four horizons has these three corners for every \(\sigma>\sigma_{\mathrm{c}}\), as in the example of Figure~\ref{fig:horizon-boundaries}. Each of the two zeros of \(D\) gives one corner with a triple horizon, so it remains to show that the maxima of \(H\) have equal heights at a single point. Let \(B/A\) increase from the local minimum of \(W\) to its local maximum. The right maximum of \(H\) is lower than the left one at the beginning and higher at the end, since at either end the stationary inflection point is below the remaining maximum. The height of each maximum changes with \(B/A\) at the rate \(x^2/(x+\sigma)^3\), which increases with \(x\) for \(2<x<2\sigma\). The height of the right maximum minus that of the left one is therefore increasing and vanishes once. The common height then fixes \(A\).

\subsection{Inner-extremal configurations and fine-tuning}\label{inner-extremal-configurations-and-fine-tuning}

A triple horizon occurs when the line of height \(1/A\) passes through a stationary inflection point of \(H\). On Equation~\ref{eq:horizons-boundary} the second derivative of \(f(a_1x)\) vanishes where \(D(x)=0\). At such a point the third derivative is
\begin{equation}\protect\phantomsection\label{eq:horizons-triple}{
\frac{\mathrm{d}^3 f(a_1x)}{\mathrm{d}x^3}
=\frac{Ax(2\sigma-x)}{(x+\sigma)^4}\frac{\mathrm{d}^2W}{\mathrm{d}x^2}.
}\end{equation}

For \(\sigma>\sigma_{\mathrm{c}}\) there are two such points, one at each zero of \(D\), and they differ in which horizon is triple. At the smaller zero \(W\) has a maximum and the third derivative is negative. The profile keeps growing beyond this point to its only maximum and then crosses the line once more, so that the solution has a triple inner horizon and a simple event horizon. At the larger zero the third derivative is positive and the maximum of \(H\) lies at smaller \(x\), so the inner horizon is simple and the event horizon is triple. Both types of solution are also known for electrically charged black holes with a central singularity \citep{Gao:2025plm}, and the conditions for triply degenerate horizons have been derived for dyonic black holes with a central singularity \citep{Hod:2024shg}.

We now consider only the solutions with a triple inner horizon, which we call the inner-extremal branch, and write \(x_\pm=r_\pm/a_1\). The branch can be given in closed form if the position \(x_-\) of the triple horizon is used as the parameter. Solving \(D(x_-)=0\) for \(\sigma\) and substituting into Equation~\ref{eq:horizons-boundary}, we find
\begin{equation}\protect\phantomsection\label{eq:horizons-family}{
\begin{aligned}
\sigma&=\frac{x_-(x_--1)}{x_--3},\\
A&=\frac{(x_-+1)^5}{3x_-^2(x_-^2-2x_-+3)},\\
B&=\frac{16x_-(x_--2)^5}{3(x_--3)^3(x_-^2-2x_-+3)}.
\end{aligned}
}\end{equation}

The range of \(x_-\) follows from the first equation. Positive \(\sigma\) requires \(x_->3\), because \(x_->2\). Since \(x_-\) is the smaller zero of \(D\), it satisfies \(2x_-<1+\sigma\), which is equivalent to \(x_-^2-6x_-+3<0\). Hence, the triple inner horizon exists for \(3<x_-<3+\sqrt{6}\). On this interval \(\sigma\) decreases monotonically from infinity to \(\sigma_{\mathrm{c}}\), so there is exactly one inner-extremal solution, in units of \(a_1\), for each \(\sigma>\sigma_{\mathrm{c}}\).

At the lower end of the range of \(\sigma\) the two zeros of \(D\) coincide, at
\begin{equation}\protect\phantomsection\label{eq:horizons-endpoint}{
x_-=x_+=3+\sqrt{6}=\frac{1+\sigma_{\mathrm{c}}}{2}.
}\end{equation}
For \(\sigma=\sigma_{\mathrm{c}}\) the derivative of \(W\) has a double zero at \(3+\sqrt{6}\), so the factor \(W-B/A\) in Equation~\ref{eq:horizons-stationary} has a triple zero if \(B/A=W(3+\sqrt{6})\). The metric function decreases up to this point and increases beyond it. With the amplitudes of Equation~\ref{eq:horizons-family} its minimum is zero. The horizon is then quadruple, \(f\) does not change sign and there are no other horizons.

At the critical scale ratio the triple inner horizon thus merges with the event horizon, and a regular black hole with a triple inner horizon and a separate simple event horizon exists only for \(\sigma>\sigma_{\mathrm{c}}\). Since \(\sigma^4=\alpha_2/\alpha_1\), this means that the two couplings must differ by a factor of more than \(\sigma_{\mathrm{c}}^4\simeq9.6\times10^3\). Quadruple horizons are also found in dyonic and electric solutions with a central singularity \citep{Hod:2024shg, Gao:2025plm}.

To locate the event horizon, we factor the triple zero out of the metric function. The remaining factor determines the event horizon and shows explicitly that the inner-extremal solutions have no further horizons. The metric function can be written as
\begin{equation}\protect\phantomsection\label{eq:horizons-cubic}{
\begin{aligned}
f(a_1x)&=\frac{(x-x_-)^3 C(x)}{(x+1)^3(x+\sigma)^3},\\
C(x)&=x^3+\bigl[3(1+\sigma+x_-)-A-B\bigr]x^2\\
&\quad-\frac{3\sigma^2[x_-(1+\sigma)+\sigma]}{x_-^4}x-\frac{\sigma^3}{x_-^3}.
\end{aligned}
}\end{equation}

The linear and constant coefficients of \(C\) are negative and the cubic one is positive. Whatever the sign of the quadratic coefficient, the coefficients change sign once, and by Descartes\textquotesingle{} rule \(C\) has exactly one positive root, which is simple. Since the third derivative in Equation~\ref{eq:horizons-triple} is negative at \(x_-\), we have \(C(x_-)<0\), so this root is larger than \(x_-\) and is the event horizon \(x_+\). As \(\sigma\to\sigma_{\mathrm{c}}\) it approaches \(x_-\), where \(C(3+\sqrt{6})=0\), and joins the triple root.

\begin{figure}
\centering
\includegraphics[keepaspectratio,alt={Metric function on the inner-extremal branch (left) and an enlarged view near f equals 0 (right). Filled circles denote the triple inner horizon and the simple event horizon. The open circle denotes the quadruple horizon at sigma sub c.}]{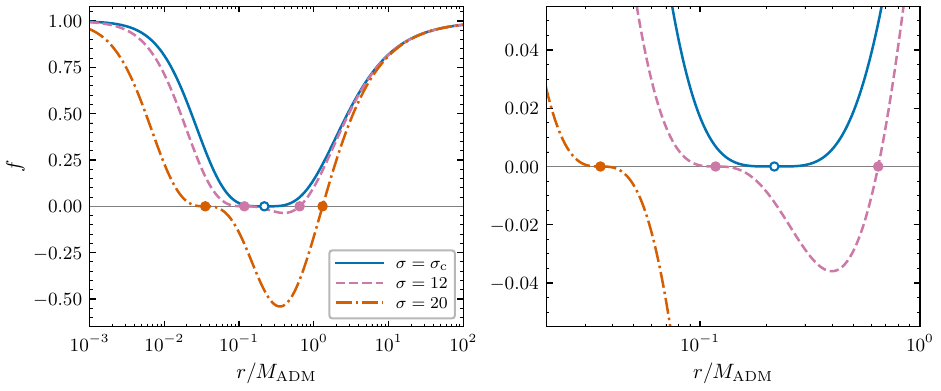}
\caption{Metric function on the inner-extremal branch (left) and an enlarged view near \(f=0\) (right). Filled circles denote the triple inner horizon and the simple event horizon. The open circle denotes the quadruple horizon at \(\sigma_{\mathrm{c}}\).}\label{fig:metric-functions}
\end{figure}

The metric function is shown in Figure~\ref{fig:metric-functions} for \(\sigma_{\mathrm{c}}\) and two larger scale ratios. At \(\sigma_{\mathrm{c}}\) it touches zero at the quadruple horizon without changing sign, whereas for \(\sigma=12\) and \(20\) it crosses zero with vanishing slope at the triple inner horizon and with positive slope at the event horizon. In units of the ADM mass the inner horizon lies inside the quadruple radius and the event horizon outside it. The separation between them and the depth of the minimum of \(f\) are larger at \(\sigma=20\) than at \(\sigma=12\).

So far we have described the branch by the amplitudes \(A\) and \(B\). To see what inner extremality requires of the theory and of the solution, we write the branch in terms of the weights and the magnetic charge. Inverting Equation~\ref{eq:horizons-profile} with \(w_1+w_2=1\), we find
\begin{equation}\protect\phantomsection\label{eq:horizons-tuning}{
\begin{aligned}
\frac{w_2}{w_1}&=\sigma\frac{B}{A},\\
q&=3(A+\sigma B).
\end{aligned}
}\end{equation}

The first relation is a condition on the theory: for a given \(\sigma=(\alpha_2/\alpha_1)^{1/4}>\sigma_{\mathrm{c}}\) it fixes both weights, and \(\alpha_1\) is free and sets the length scale. The second relation is a condition on the solution: in a theory with the required weights it fixes \(q\) and hence, by Equation~\ref{eq:magnetic-variables}, a unique charge magnitude, and regularity then fixes the mass, \(M_{\mathrm{ADM}}=M_{\mathrm{em}}\), by Equation~\ref{eq:magnetic-energy}.

The required ratio \(w_2/w_1\) grows with \(\sigma\), so a larger separation of the scales needs a larger contribution of the second term to the weak-field Lagrangian. The charge-to-mass ratio \(|Q_m|/M_{\mathrm{ADM}}=2\sqrt{q}/(A+B)\) behaves in the opposite way. By Equation~\ref{eq:horizons-family} the derivative of its square with respect to \(x_-\) is the product of \(6-(x_--3)^2\) and a positive function for \(3<x_-<3+\sqrt{6}\). The charge-to-mass ratio therefore decreases monotonically with \(\sigma\) along the whole branch, from \(\sqrt{8181}/62\simeq 1.46\) at \(\sigma_{\mathrm{c}}\), and falls off as \(18\sqrt{3}/\sigma\) for large \(\sigma\). For \(\sigma\) below about \(23.1\) it is larger than unity, the extremal Reissner-Nordström value, so a Reissner-Nordström solution with the same mass and charge would have no horizon.

\subsection{Limiting behavior and surface gravity}\label{limiting-behavior-and-surface-gravity}

We now show that for widely separated scales the exterior approaches that of a Schwarzschild black hole, while the radius of the triple inner horizon tends to zero in units of the ADM mass. In the limit \(\sigma\to\infty\) along the inner-extremal branch the theory itself changes, since the weights are tuned for each \(\sigma\). Expanding Equation~\ref{eq:horizons-family}, we obtain
\begin{equation}
\protect\phantomsection\label{eq:horizons-large-scale}{
\begin{aligned}
x_-&=3+\frac{6}{\sigma}+O(\sigma^{-2}),\\
A&=\frac{512}{81}\left[1+O(\sigma^{-1})\right],\\
B&=\frac{\sigma^3}{81}\left[1+O(\sigma^{-1})\right].
\end{aligned}
}
\end{equation}
It follows that \(w_1\sim512/\sigma^4\) and \(q\sim\sigma^4/27\). The first weight tends to zero, but the contribution of the first term to the metric at the inner horizon stays finite and nonzero, so the triple horizon persists.

At the event horizon, on the other hand, the second term dominates: the first term contributes a fraction \(A/(A+B)=O(\sigma^{-3})\) of the mass, and \((a_2-a_1)/(2M_{\mathrm{ADM}})=O(\sigma^{-2})\). Near \(r=2M_{\mathrm{ADM}}\) the metric function and its derivative with respect to \(r/(2M_{\mathrm{ADM}})\) therefore differ from those of the one-scale function \(1-2M_{\mathrm{ADM}}r^2/(r+a_2)^3\) by \(O(\sigma^{-5})\). In the Schwarzschild limit \(a_2/M_{\mathrm{ADM}}\to0\), this function has a simple zero at \(r=2M_{\mathrm{ADM}}\), and expanding about it gives
\begin{equation}\protect\phantomsection\label{eq:horizons-outer}{
r_+=2M_{\mathrm{ADM}}-3a_2-\frac{3a_2^2}{2M_{\mathrm{ADM}}}+O(M_{\mathrm{ADM}}\sigma^{-5}).
}\end{equation}
In units of the ADM mass, the event horizon thus approaches its Schwarzschild radius from below.

Finally, we compute the surface gravities \(\kappa_\pm=f'(r_\pm)/2\), defined with the static Killing vector normalized at infinity and with their sign retained \citep{DiFilippo:2026QTGMassInflation}. The triple zero gives \(\kappa_-=0\). For the event horizon Equation~\ref{eq:horizons-cubic} yields
\begin{equation}\protect\phantomsection\label{eq:horizons-gravity}{
\kappa_+=\frac{(x_+-x_-)^3}{2a_1(x_++1)^3(x_++\sigma)^3}
\left.\frac{\mathrm{d}C}{\mathrm{d}x}\right|_{x_+}.
}\end{equation}
Since \(C\) has positive slope at its simple root \(x_+\), the surface gravity of the event horizon is positive for all \(\sigma>\sigma_{\mathrm{c}}\). This means that these black holes have a nonzero Hawking temperature, although the surface gravity of the inner horizon vanishes. The temperature vanishes at \(\sigma_{\mathrm{c}}\), where the two horizons merge.

For large \(\sigma\) we have \(2M_{\mathrm{ADM}}f'(r_+)=1-3[a_2/(2M_{\mathrm{ADM}})]^2+O(\sigma^{-5})\), where the displacement of the horizon in Equation~\ref{eq:horizons-outer} cancels the term linear in \(a_2/M_{\mathrm{ADM}}\). With \(a_2/(2M_{\mathrm{ADM}})\sim81/\sigma^2\), the radii and the surface gravity in units of the ADM mass are
\begin{equation}\protect\phantomsection\label{eq:horizons-limits}{
\begin{aligned}
\frac{r_-}{M_{\mathrm{ADM}}}&=\frac{486}{\sigma^3}+O(\sigma^{-4}),\\
\frac{r_+}{M_{\mathrm{ADM}}}&=2-\frac{486}{\sigma^2}+O(\sigma^{-3}),\\
M_{\mathrm{ADM}}\kappa_+&=\frac{1}{4}\left[1-\frac{19683}{\sigma^4}+O(\sigma^{-5})\right].
\end{aligned}
}\end{equation}

\begin{figure}
\centering
\includegraphics[keepaspectratio,alt={Horizon radii along the inner-extremal branch, in units of the ADM mass. The open circle denotes the quadruple horizon at sigma sub c. The dotted line shows the Schwarzschild limit of the event horizon radius.}]{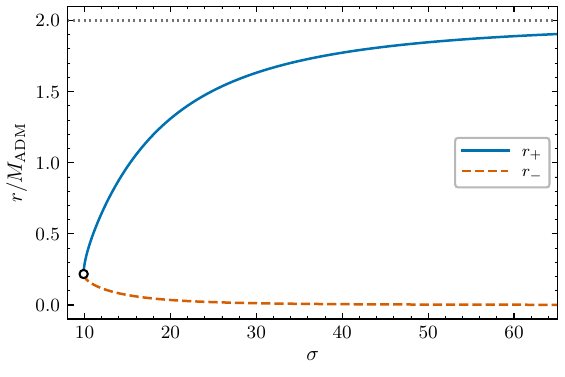}
\caption{Horizon radii along the inner-extremal branch, in units of the ADM mass. The open circle denotes the quadruple horizon at \(\sigma_{\mathrm{c}}\). The dotted line shows the Schwarzschild limit of the event horizon radius.}\label{fig:horizon-gravity}
\end{figure}

The horizon radii are shown in Figure~\ref{fig:horizon-gravity}. By Equation~\ref{eq:horizons-limits}, at large \(\sigma\) the surface gravity of the event horizon approaches its Schwarzschild value faster than the radius does. The exterior geometry is then close to that of a Schwarzschild black hole of the same mass, with deviations in \(f\) of order \(\sigma^{-2}\) near the event horizon.

\section{Energy conditions, causality and angular instability}\label{sec:admissibility}

\subsection{Energy conditions}\label{energy-conditions}

In this section we study whether the inner-extremal black holes are physically acceptable outside the event horizon. We first consider the energy conditions and then the propagation of electromagnetic perturbations, which is known to be unstable near a regular center. We find a second region of angular instability at larger radii, and determine for which scale ratios it is hidden behind the event horizon.

The magnetic stress-energy tensor in Equation~\ref{eq:magnetic-field-equations} is proportional to the metric in the two-dimensional plane orthogonal to the spheres of symmetry. The energy density \(\rho\) and the radial pressure \(p_r\) are therefore the same for all radially moving observers, and the expressions below hold on both sides of the horizons. With the normalization of Equation~\ref{eq:horizons-density} we have
\begin{equation}\protect\phantomsection\label{eq:admissibility-stress}{
\begin{aligned}
\rho=-p_r&=\frac{Q_m^2}{8\pi}\sum_{i=1}^2\frac{w_i}{(r+a_i)^4},\\
p_t&=\frac{Q_m^2}{8\pi}\sum_{i=1}^2\frac{w_i(r-a_i)}{(r+a_i)^5},
\end{aligned}
}\end{equation}
where \(p_t\) is the tangential pressure, which is the same in both angular directions. At the center both pressures are equal to \(-\rho(0)\), as for a cosmological constant, while \(p_t/\rho\to1\) at infinity, as for a Maxwell field.

Since \(p_r=-\rho\), the null energy condition is saturated in the radial direction. In the angular directions it involves the sum
\begin{equation}\protect\phantomsection\label{eq:admissibility-weak}{
\rho+p_t=\frac{Q_m^2}{4\pi}\sum_{i=1}^2\frac{w_i r}{(r+a_i)^5},
}\end{equation}
which is positive for \(r>0\) and vanishes at the center. As the energy density is also positive, the null and weak energy conditions hold everywhere in the spacetime.

The dominant energy condition also requires that \(|p_r|\) and \(|p_t|\) do not exceed \(\rho\). The first is equal to \(\rho\). For the second, replacing \(r\) in the numerator of each term of Equation~\ref{eq:admissibility-weak} by \(a_i\) gives \(\rho-p_t\), which is positive. Hence, the dominant energy condition also holds everywhere, as it does for a single scale \citep{Tomizawa:2023vir}.

The strong energy condition is different. Besides the null energy condition it requires \(\rho+p_r+2p_t=2p_t\geq0\), so it fails wherever the tangential pressure is negative. A triple inner horizon always has such a region next to it. By Equation~\ref{eq:magnetic-angular} we have \((rf)''=16\pi r p_t\). At the triple horizon the left-hand side vanishes, and its derivative is \(r_-f'''(r_-)<0\). The tangential pressure thus changes from positive to negative at \(r_-\), and the strong energy condition fails just outside the inner horizon. This argument uses only the multiplicity and orientation of the horizon, so it applies in Einstein gravity to any triple inner horizon of this kind with \(p_r=-\rho\) and vanishing cosmological constant, whether or not the center is regular \citep{RodriguesSilvaSiqueira2020}.

It remains to find where the strong energy condition holds again. On the inner-extremal branch \(3<x_-<3+\sqrt{6}\), \(p_t\) is negative for \(0\leq x\leq1\) and positive for \(x\geq\sigma\) by Equation~\ref{eq:admissibility-stress}. Since it changes from positive to negative at \(x_-\), it has at least one zero on either side. For \(1<x<\sigma\) the equation \(p_t=0\) can be written as
\begin{equation}\protect\phantomsection\label{eq:admissibility-strong}{
\frac{w_2}{w_1}=\frac{(x-1)(x+\sigma)^5}{(\sigma-x)(x+1)^5}.
}\end{equation}
The derivative of the right-hand side has the sign of \(3x^2-2(1+\sigma)x+3\sigma\), so this equation has at most three solutions, counting multiplicity. The tangential pressure therefore has exactly three zeros, \(x_{p,1}<x_-<x_{p,3}\), and the strong energy condition holds for \(x_{p,1}\leq x\leq x_-\) and \(x\geq x_{p,3}\).

The event horizon lies in the second of these regions: between \(x_-\) and \(x_{p,3}\) the function \(rf\) is strictly concave, and at \(x_-\) both its value and its slope vanish. It is therefore negative up to and including \(x_{p,3}\), which implies \(x_+>x_{p,3}\). Thus, all four energy conditions hold at the event horizon and everywhere outside it.

\subsection{Effective geometry and angular instability}\label{effective-geometry-and-angular-instability}

Whether perturbations of the electromagnetic field propagate causally on this background is a separate question. For a Lagrangian depending only on \(\mathcal{F}\), one of the two polarizations follows the null cone of the spacetime metric \citep{Murk:2024nod}. In the geometric optics limit the other, extraordinary polarization propagates along the null cone of the effective metric \citep{Novello:1999pg, Bronnikov2001}
\begin{equation}\protect\phantomsection\label{eq:admissibility-geometry}{
g_{\mathrm{eff}}^{\mu\nu}=\mathcal{L}_{\mathcal{F}}g^{\mu\nu}
-4\mathcal{L}_{\mathcal{F}\mathcal{F}}F^\mu{}_{\alpha}F^{\alpha\nu},
}\end{equation}
where \(\mathcal{L}_{\mathcal{F}\mathcal{F}}\) is the second derivative with respect to \(\mathcal{F}\). For a magnetic solution, on both sides of a horizon its radial speed is unity, but its squared angular propagation speed is \citep{DeFeliceTsujikawa2025}
\begin{equation}\protect\phantomsection\label{eq:admissibility-speed}{
c_\Omega^2=1+\frac{2\mathcal{F}\mathcal{L}_{\mathcal{F}\mathcal{F}}}{\mathcal{L}_{\mathcal{F}}}.
}\end{equation}

To determine the sign of \(c_\Omega^2\) we differentiate Equation~\ref{eq:magnetic-mixture} and evaluate the result on the magnetic solution,
\begin{equation}\protect\phantomsection\label{eq:admissibility-response}{
\begin{aligned}
\mathcal{L}_{\mathcal{F}}&=\sum_{i=1}^2 w_i\left(\frac{r}{r+a_i}\right)^5,\\
\mathcal{L}_{\mathcal{F}}c_\Omega^2&=\sum_{i=1}^2 w_i\frac{r^5(2r-3a_i)}{2(r+a_i)^6}
=-\frac{2\pi r^5}{Q_m^2}\frac{\mathrm{d}p_t}{\mathrm{d}r}.
\end{aligned}
}\end{equation}
At every finite \(r>0\) we have \(0<\mathcal{L}_{\mathcal{F}}<1\) and \(c_\Omega^2<1\). Where \(c_\Omega^2>0\), both polarizations share a common time direction with the spacetime metric and propagation is causal. At \(c_\Omega^2=0\) the effective metric is degenerate. Where \(c_\Omega^2<0\) it is still Lorentzian, but its time direction is in the plane orthogonal to the spheres of symmetry and is spacelike for the spacetime metric. There is then no common time normal for the two polarizations \citep{Chaverra:2016ttw}, and the equations are not hyperbolic with respect to the spacetime time direction.

Causality and the energy conditions constrain the tangential pressure in different ways, as the second relation in Equation~\ref{eq:admissibility-response} shows: the strong energy condition depends on the sign of \(p_t\), whereas \(c_\Omega^2\) and the radial derivative of \(p_t\) have opposite signs.

Causality and the strong energy condition are related if causality is imposed for all fields. For theories with zero vacuum energy, causality implies the strong energy condition \citep{Russo:2024xnh, HaleEtAl2026}. Extending an argument of \citep{HaleEtAl2026}, it was also shown that spherically symmetric, asymptotically flat charged black holes in causal theories have at most two horizons \citep{RussoTownsend2026}. For nonzero charge these hypotheses imply \(p_t>0\) at every finite \(r>0\), whereas \(p_t\) vanishes at a triple horizon. Hence, in Einstein gravity with vanishing cosmological constant, a globally causal theory of this kind cannot support a triple inner horizon.

Causality cannot hold for all fields in our theory, since it is violated for some electromagnetic fields in every theory with a Lagrangian depending only on \(\mathcal{F}\), except Maxwell theory \citep{Schellstede:2016zue}. The argument uses fields with both electric and magnetic components, so purely magnetic solutions have to be considered separately. In Einstein gravity a causal nonlinear electrodynamics with a weak-field expansion and a Maxwell weak-field limit admits no regular, static, spherically symmetric charged black holes \citep{RussoTownsend2026}. Our Lagrangian has the Maxwell limit but is nonanalytic at zero field, since Equation~\ref{eq:magnetic-weak-field} contains fractional powers of \(\mathcal{F}\). For a regular magnetic center, however, an argument given in \citep{Bronnikov:2022ofk} applies without this assumption: \(\mathcal{L}_{\mathcal{F}}>0\) and \(c_\Omega^2\geq0\) cannot both hold at all sufficiently large field strengths if \(\mathcal{L}\) has a finite strong-field limit. The question for a black hole is therefore where the violation occurs, and whether the event horizon encloses it.

We begin at the center. As \(r\to0\) each term in \(\mathcal{L}_{\mathcal{F}}\) vanishes as \(r^5\), and its contribution to \(\mathcal{L}_{\mathcal{F}}c_\Omega^2\) is \(-3/2\) times as large. Hence \(c_\Omega^2\to-3/2\) at the center for all positive weights and length scales. This is the general limit for regular magnetic black holes with \(c_3\ne0\) in Equation~\ref{eq:admissibility-smoothness}, \citep{DeFeliceTsujikawa2025}. In the limit of large multipole number a negative squared speed leads to exponentially growing odd-parity electromagnetic modes, with a local growth rate proportional to the multipole number. This is the angular Laplacian instability of the regular core.

A triple inner horizon also leads to an angular instability between the two horizons, and this is not specific to our Lagrangian. To see where causality fails, we use the relation between causality and the monotonicity of the tangential pressure due to Russo and Townsend \citep{Russo:2024xnh}. The tangential pressure vanishes at \(r_-\), is negative just outside and must vanish again before \(r_+\), since otherwise \(rf\) could not return to zero. Between \(r_-\) and this second zero \(r^2\rho\) grows from its value \(1/(8\pi)\), so at the second zero \(\rho>0\) and hence \(\mathcal{L}_{\mathcal{F}}>0\). Just inside it \(p_t\) increases with \(r\) at some points, where \(c_\Omega^2<0\) by Equation~\ref{eq:admissibility-response}. This result holds for magnetic solutions of any twice continuously differentiable \(\mathcal{L}(\mathcal{F})\), even with a singular center. Between the horizons \(f<0\) and \(r\) is a time coordinate, but the squared angular propagation speed is unchanged \citep{DeFeliceTsujikawa2025}. Where \(c_\Omega^2<0\), short-wavelength angular perturbations admit modes that grow exponentially as \(r\) decreases, with a local growth rate proportional to \(\ell\).

In the two-scale model the extent of this second unstable region can be found explicitly. By Equation~\ref{eq:admissibility-response} each scale contributes to \(\mathcal{L}_{\mathcal{F}}c_\Omega^2\) with a negative sign for \(r<3a_i/2\) and a positive sign beyond, so the two contributions compete for \(3a_1/2<r<3a_2/2\). On the open inner-extremal branch the smaller scale dominates at the triple inner horizon and \(c_\Omega^2\) is positive there, while at larger radii the larger scale takes over and \(c_\Omega^2\) becomes negative again.

The boundaries of this region follow from the tangential pressure. Since \(p_t\) has three simple zeros and tends to zero from above at infinity, it has a maximum between \(x_{p,1}\) and \(x_-\), a minimum between \(x_-\) and \(x_{p,3}\), and another maximum outside \(x_{p,3}\). These three extrema are zeros of \(c_\Omega^2\). To see that there are no others, we write the condition \(c_\Omega^2=0\) for \(x>0\) as
\begin{equation}\protect\phantomsection\label{eq:admissibility-angular}{
(2x-3)(x+\sigma)^6+\frac{w_2}{w_1}(2x-3\sigma)(x+1)^6=0.
}\end{equation}
All positive solutions lie in \(3/2<x<3\sigma/2\). Solving for \(w_2/w_1\) in this interval gives a function whose derivative has the sign of \(x^2-(1+\sigma)x+2\sigma\), so there are at most three of them, counting multiplicity. We denote them by \(x_{\Omega,1}\), \(x_{\Omega,2}\) and \(x_{\Omega,3}\) in increasing order and have
\begin{equation}\protect\phantomsection\label{eq:admissibility-ordering}{
x_{p,1}<x_{\Omega,1}<x_-<x_{\Omega,2}<x_{p,3}<x_{\Omega,3}.
}\end{equation}
The angular instability is therefore present in two separate regions: the core \(0<x<x_{\Omega,1}\) and the shell \(x_{\Omega,2}<x<x_{\Omega,3}\). In both of them the tangential pressure increases with radius.

We can now locate these regions relative to the horizons. The triple inner horizon lies between them, in the interval \(x_{\Omega,1}<x<x_{\Omega,2}\) where both polarizations propagate causally, so the core region is always inside the inner horizon. For the outer region we know that \(x_+>x_{p,3}\), so its inner edge \(x_{\Omega,2}\) is behind the event horizon, but \(x_{\Omega,3}\) can lie on either side.

Along the branch Equation~\ref{eq:horizons-family} the difference \(x_+-x_{\Omega,3}\) changes sign exactly once, at a scale ratio \(\sigma_\star\simeq10.824\), as shown in Appendix \ref{sec:crossing}. For \(\sigma>\sigma_\star\) both unstable regions are hidden behind the event horizon, and propagation is causal at the event horizon and everywhere outside it. For \(\sigma_{\mathrm{c}}<\sigma<\sigma_\star\) the angular instability extends into the exterior, over \(x_+<x<x_{\Omega,3}\), although all four energy conditions hold there. At \(\sigma=\sigma_\star\) the effective metric degenerates on the event horizon, but the open exterior is still hyperbolic.

On the other hand, \(c_\Omega^2\) is positive outside the event horizon of every charged black hole in the two-scale model of \citep{Ovgun2026TwoScale}, because both \(\mathcal{L}_{\mathcal{F}}\) and \(\mathcal{L}_{\mathcal{F}}+2\mathcal{F}\mathcal{L}_{\mathcal{F}\mathcal{F}}\) are positive there. When the weak energy condition holds, the second combination has a single noncentral zero, which always lies behind the event horizon. On our inner-extremal branch \(c_\Omega^2\) has three zeros instead, and for \(\sigma<\sigma_\star\) the outermost one lies in the exterior.

\begin{figure}
\centering
\includegraphics[keepaspectratio,alt={Combinations that enter the energy conditions for inner-extremal solutions. Dashed vertical lines denote the triple inner horizon and solid ones the event horizon. In the shaded intervals c sub Omega squared is less than 0. The inset in the left panel shows 16 pi r squared p sub t near its small negative minimum outside the inner horizon.}]{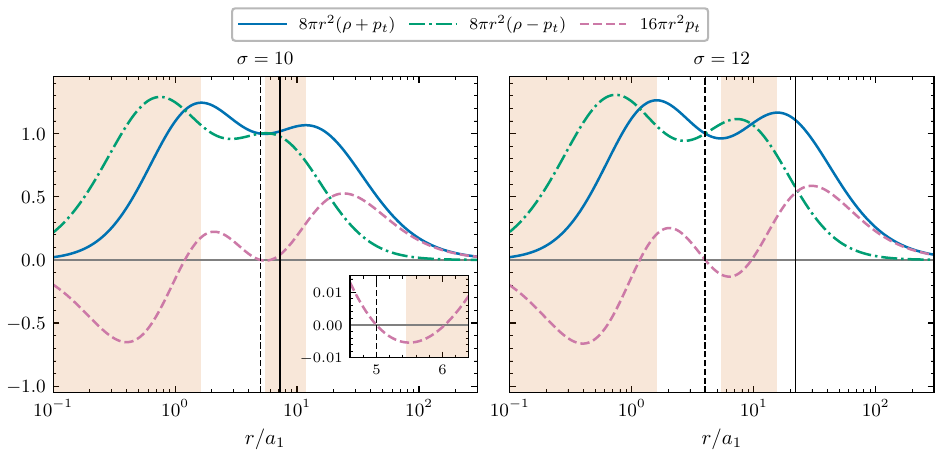}
\caption{Combinations that enter the energy conditions for inner-extremal solutions. Dashed vertical lines denote the triple inner horizon and solid ones the event horizon. In the shaded intervals \(c_\Omega^2<0\). The inset in the left panel shows \(16\pi r^2p_t\) near its small negative minimum outside the inner horizon.}\label{fig:energy-conditions}
\end{figure}

The regions where the strong energy condition is violated do not coincide with the regions of angular instability. This can be seen in Figure~\ref{fig:energy-conditions}, which shows the combinations that enter the energy conditions for scale ratios on either side of \(\sigma_\star\). Both \(\rho+p_t\) and \(\rho-p_t\) are positive for \(r>0\), whereas \(2p_t\) changes sign three times. In particular, the strong energy condition is violated for \(x_-<x<x_{\Omega,2}\), where propagation is causal, and it holds for \(x_{p,3}\leq x<x_{\Omega,3}\) in spite of the angular instability. The unstable regions can also be recognized from \(r^2(\rho+p_t)\), which is proportional to \(\sqrt{\mathcal{F}}\,\mathcal{L}_{\mathcal{F}}\) and increases with \(r\) where \(c_\Omega^2<0\) \citep{Bronnikov2001}.

\section{Exterior linear stability}\label{sec:stability}

\subsection{Coupled perturbation equations}\label{coupled-perturbation-equations}

In Section~\ref{sec:admissibility} we found that for \(\sigma_{\mathrm c}<\sigma<\sigma_\star\) the angular instability extends outside the event horizon. That result was obtained in the limit of large multipole number \(\ell\). To determine whether the exterior is linearly stable, we now consider the coupled gravitational and electromagnetic perturbations at finite \(\ell\).

We expand the perturbations in tensor spherical harmonics. The background metric is even under parity, but the magnetic field in Equation~\ref{eq:magnetic-flux} is odd. There are therefore two types of coupled perturbations: in type I the odd-parity metric perturbations couple to the even-parity electromagnetic perturbations, and in type II the even-parity metric perturbations couple to the odd-parity electromagnetic perturbations \citep{Nomura:2020tpc}. Since the angular instability affects the odd-parity electromagnetic perturbation \citep{DeFeliceTsujikawa2025}, it can appear only in type II, where this perturbation is coupled to gravity.

Both fields are dynamical for \(\ell\geq2\), whereas for \(\ell=1\) only one electromagnetic degree of freedom propagates in each sector. The monopole has no propagating degree of freedom, and a change of the ADM mass at fixed magnetic charge and couplings is static. The no-ghost condition is \(\mathcal{L}_{\mathcal{F}}>0\) in both sectors \citep{Nomura:2020tpc} and is satisfied by Equation~\ref{eq:admissibility-response}.

For \(\ell\geq2\) we use the master equations of Chaverra et al. \citep{Chaverra:2016ttw}. Let \(\boldsymbol{\Psi}\) denote the column vector of gauge-invariant master variables, with the gravitational variable first. With time dependence \(e^{-i\omega t}\) and tortoise coordinate \(\mathrm{d}r_*/\mathrm{d}r=1/f\), the equations in either sector take the form
\begin{equation}\protect\phantomsection\label{eq:stability-wave}{
\left(\frac{\mathrm{d}^2}{\mathrm{d}r_*^2}+\omega^2-fV\right)\boldsymbol{\Psi}=0,
}\end{equation}
where \(V\) is a symmetric matrix. The potential of type I is given in \citep{Chaverra:2016ttw}, and that of type II, including the potential of its electromagnetic dipole, in Appendix \ref{sec:potentials}.

At large \(\ell\) the diagonal entries of \(V\) grow as \(\ell^2\) but the coupling between the two master variables grows only as \(\ell\). The leading diagonal term is \(\ell(\ell+1)/r^2\) in both entries in type I and in the gravitational entry in type II, whereas in the electromagnetic entry in type II it is \(\ell(\ell+1)c_\Omega^2/r^2\), which is negative wherever \(c_\Omega^2<0\). The angular instability thus enters the radial problem as a negative potential term that grows with \(\ell\).

The boundary conditions are those of quasinormal modes, which are purely ingoing at the event horizon and purely outgoing at spatial infinity \citep{Konoplya:2011qq}. With our time convention the radial factors are \(e^{-i\omega r_*}\) as \(r_*\to-\infty\) and \(e^{i\omega r_*}\) as \(r_*\to+\infty\), and modes with \(\operatorname{Im}\omega>0\) grow in time. For \(\operatorname{Im}\omega>0\) both factors decay exponentially, so the master variables are square integrable. Since \(fV\) is real, symmetric, bounded on \(r>r_+\) and independent of \(\omega\), the radial operator \(-\mathrm{d}^2/\mathrm{d}r_*^2+fV\) is self-adjoint and \(\omega^2\) is real. Thus, every growing mode has a purely imaginary frequency.

\subsection{Exterior stability and instability criteria}\label{exterior-stability-and-instability-criteria}

The following conditions are sufficient but not necessary to exclude exponentially growing modes for general Lagrangians \(\mathcal{L}(\mathcal{F})\). Neither sector of a magnetic black hole has exponentially growing modes if \(\mathcal L>0\), \(\mathcal L_{\mathcal F}>0\) and \(0<fc_\Omega^2<3\) for all \(r>r_+\) \citep{Moreno:2002gg, Chaverra:2016ttw, Nomura:2020tpc}. The upper bound comes from the condition \(fc_\Omega^2<\ell(\ell+1)/2\) for the coupled multipoles, which is most restrictive for the quadrupole.

For the inner-extremal black holes only one of these conditions can fail. Both \(\mathcal L\) and \(\mathcal L_{\mathcal F}\) are positive, and the upper bound is always satisfied since \(0<f<1\) and \(c_\Omega^2<1\) outside the event horizon. This leaves the sign of \(c_\Omega^2\), which matters only in type II. In type I, \(\mathcal L_{\mathcal F}>0\) is enough to exclude growing modes, both for \(\ell\geq2\) and for the electromagnetic dipole \citep{Moreno:2002gg, Nomura:2020tpc}, and this holds on the whole branch. In type II, the dipole has no growing modes if \(c_\Omega^2>0\) for all \(r>r_+\) \citep{Moreno:2002gg}, so the same condition covers all multipoles. By the results of Section~\ref{sec:admissibility} this condition is satisfied for \(\sigma\geq\sigma_\star\).

For \(\sigma_{\mathrm c}<\sigma<\sigma_\star\) the condition is violated in the interval \(x_+<x<x_{\Omega,3}\). The test function argument of Moreno and Sarbach \citep{Moreno:2002gg} shows that this leads to growing modes. Consider the radial operator of Equation~\ref{eq:stability-wave} on square-integrable master variables, where its eigenvalues are the values of \(\omega^2\). We evaluate its quadratic form for a vanishing gravitational variable and a fixed, nonzero smooth electromagnetic variable with compact support in the interval, where \(c_\Omega^2<0\). By Equation~\ref{eq:stability-even} the term \(f\ell(\ell+1)c_\Omega^2/r^2\) gives a negative contribution that grows in magnitude as \(\ell^2\), while all others stay bounded, so the quadratic form is negative for sufficiently large \(\ell\). Since \(fV\) vanishes at both ends of the range of \(r_*\), the continuous spectrum of the operator is nonnegative, and a negative quadratic form implies an eigenvalue \(\omega^2<0\). The corresponding mode grows exponentially in time and decays at the event horizon and at infinity. Thus, growing type II modes exist for all sufficiently large \(\ell\), however narrow the interval is.

On the inner-extremal branch \(\sigma_\star\) is therefore the boundary between exteriors with and without exponentially growing modes. To have none, the two length scales must differ by at least the factor \(\sigma_\star\), which is a stronger requirement than the condition \(\sigma>\sigma_{\mathrm c}\) for a triple inner horizon and a separate event horizon. The deformed Reissner-Nordström black holes of \citep{Chaverra:2016ttw} become unstable in a similar way, when the ratio of the deformation length to the event horizon radius is larger than \(1/\sqrt{2}\). In our case the threshold is a ratio of the two scales of the theory.

\begin{figure}
\centering
\includegraphics[keepaspectratio,alt={Squared angular propagation speed along the inner-extremal branch. Filled circles denote the triple inner horizons and the open circle the quadruple horizon at sigma sub c. The vertical line denotes the event horizon and the horizontal dotted line the central limit minus 3 over 2.}]{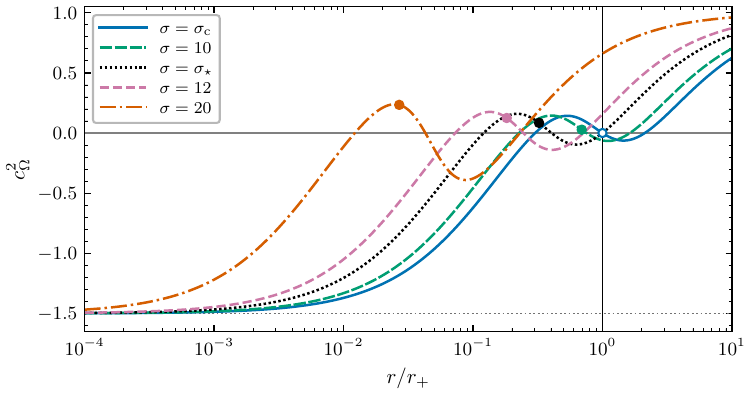}
\caption{Squared angular propagation speed along the inner-extremal branch. Filled circles denote the triple inner horizons and the open circle the quadruple horizon at \(\sigma_{\mathrm{c}}\). The vertical line denotes the event horizon and the horizontal dotted line the central limit \(-3/2\).}\label{fig:causal-stability}
\end{figure}

As \(\sigma\) increases, the second interval with \(c_\Omega^2<0\) moves inward relative to the event horizon (see Figure~\ref{fig:causal-stability}). It begins at the quadruple horizon for \(\sigma=\sigma_{\mathrm{c}}\) and contains the event horizon at \(\sigma=10\). At \(\sigma=\sigma_\star\) its outer end reaches the event horizon, and for \(\sigma=12\) and \(20\) it lies between the two horizons.

\subsection{Growth rates at large multipoles}\label{growth-rates-at-large-multipoles}

For purely angular propagation at a fixed radius, the leading electromagnetic term in Equation~\ref{eq:stability-even} gives the local dispersion relation \(\omega^2\simeq f\ell(\ell+1)c_\Omega^2/r^2\) and hence a local growth rate proportional to \(\ell\) where \(c_\Omega^2<0\). However, the actual modes extend over a range of radii and must satisfy boundary conditions at both ends.

For fixed \(\sigma_{\mathrm c}<\sigma<\sigma_\star\), let \(\Gamma_\ell\) be the largest growth rate \(\operatorname{Im}\omega\) of the type II modes at multipole \(\ell\). Then
\begin{equation}\protect\phantomsection\label{eq:stability-growth}{
\lim_{\ell\to\infty}\frac{\Gamma_\ell}{\ell}=\left[\max_{r>r_+}\left(-\frac{fc_\Omega^2}{r^2}\right)\right]^{1/2}.
}\end{equation}
The right-hand side is the maximum over the exterior of the local growth rate per unit \(\ell\), measured with respect to the time \(t\).

To derive this limit we divide the type II equation by \(\ell(\ell+1)\). The potential \(fV^{\mathrm{II}}\) then tends to a diagonal matrix with entries \(f/r^2\) and \(fc_\Omega^2/r^2\). The convergence is uniform in the exterior. Indeed, in Equation~\ref{eq:stability-combinations} of Appendix \ref{sec:potentials}, with \(\lambda=(\ell-1)(\ell+2)\), the differences \(d_\ell-\lambda\) and \(b_\ell-\lambda\) are bounded independently of \(\ell\), and \(d_\ell>\lambda\). The radial coefficients in Equation~\ref{eq:stability-even} are regular at the event horizon and bounded at infinity. After the division the corrections to the diagonal entries are thus of order \(1/\ell^2\), and the off-diagonal entry is of order \(1/\ell\).

The limiting entry \(fc_\Omega^2/r^2\) is negative somewhere and vanishes at both ends, so it has a minimum in the exterior. The depth of this minimum limits the growth rate. The fastest growing mode corresponds to the lowest eigenvalue, and since the radial kinetic energy is nonnegative, \(-\Gamma_\ell^2/[\ell(\ell+1)]\) cannot lie below the minimum by more than a correction of order \(1/\ell\). For a fixed electromagnetic test function supported near the minimum, the kinetic energy divided by \(\ell(\ell+1)\) tends to zero. Taking first \(\ell\to\infty\) and then shrinking the support, we approach the bound and obtain Equation~\ref{eq:stability-growth}.

Since \(\Gamma_\ell\) grows without bound, there is no fastest growing mode when all multipoles are included. At large \(\ell\) the shortest growth time at each multipole decreases as \(1/\ell\). We normalize the fastest growing mode at each \(\ell\) to unit norm and give it the initial amplitude \(e^{-\sqrt{\ell}}\). Since derivatives of the normalized modes grow at most polynomially in \(\ell\), the initial data and all their derivatives tend to zero as \(\ell\to\infty\). At any \(t>0\), however, the norm of the solution grows as \(e^{\Gamma_\ell t-\sqrt{\ell}}\) and diverges in this limit. Hence, the solutions do not depend continuously on the initial data. This means that without a short-wavelength cutoff the classical linearized initial-value problem is ill-posed in this range of \(\sigma\). The corresponding argument is known for some small Lovelock black holes, where the growth rates of unstable modes are also proportional to the multipole number \citep{Reall:2014pwa}. The same scaling was found in a local analysis near the regular center of electric and magnetic black holes \citep{DeFeliceTsujikawa2025}. Here this scaling occurs outside the event horizon.

\section{Mass inflation at the inner horizon}\label{sec:inflation}

\subsection{Mass perturbations at fixed couplings}\label{mass-perturbations-at-fixed-couplings}

Among the regular solutions of a theory with the required weights, only one mass and charge magnitude give a triple inner horizon. In this section we investigate what happens to the inner horizon when the black hole accretes matter and its mass no longer has this value. Neutral radiation changes the integration constant \(M\) in Equation~\ref{eq:magnetic-mixture-mass}, but not the magnetic charge, the couplings or the weights, so we keep the charge at the value that gives the triple horizon and consider solutions with \(M=\delta M\). From now on \(f\) and \(M_{\mathrm{ADM}}\) denote the metric function and the ADM mass of the tuned solution with \(\delta M=0\). With a mass perturbation the metric function becomes \(f-2\delta M/r\). The expansion in Equation~\ref{eq:magnetic-central-expansion} shows that the center is singular for either sign of \(\delta M\).

The horizons of the solution with a mass perturbation satisfy \(rf(r)=2\delta M\), so we need the shape of \(rf\). By Equation~\ref{eq:magnetic-angular} we have \((rf)''=16\pi rp_t\). On the open inner-extremal branch \(p_t\) has three simple zeros, the middle one at \(r_-\) (Section~\ref{sec:admissibility}). Since \((rf)'\) tends to unity both at the center and at infinity and vanishes at \(r_-\), \(rf\) has one maximum inside \(r_-\) and one minimum between \(r_-\) and \(r_+\), and decreases between them. If \(2\delta M\ne0\) lies between these two extremal values, exactly one horizon is located between the two extrema. Thus, the triple horizon has become a simple one, displaced inward for \(\delta M>0\) and outward for \(\delta M<0\). For \(\delta M>0\) there is also a second simple horizon closer to the center.

The allowed range of mass perturbations is finite: at its lower end the displaced horizon merges with the event horizon, and at its upper end with the additional inner one. At \(\sigma=12\) the range extends from \(-0.76\%\) to \(0.41\%\) of \(M_{\mathrm{ADM}}\), and at \(\sigma=10\) from \(-0.0012\%\) to \(0.57\%\). The lower end tends to zero as \(\sigma\to\sigma_{\mathrm{c}}\), where the triple horizon already coincides with the event horizon. Below the lower end there is no horizon and the central singularity is naked.

For small mass perturbations the magnitude of the surface gravity \(\kappa_-\) of the displaced horizon follows from an expansion of \(rf\) to third order about \(r_-\),
\begin{equation}\protect\phantomsection\label{eq:inflation-gravity}{
|\kappa_-|\simeq\frac{|f'''(r_-)|}{4}\left[\frac{12|\delta M|}{r_-|f'''(r_-)|}\right]^{2/3},
}\end{equation}
with relative corrections of order \(|\delta M|^{1/3}\) that depend on the sign of the mass perturbation, as shown for \(\sigma=12\) in the right panel of Figure~\ref{fig:mass-inflation}. Since the exponent \(2/3\) is less than unity, the magnitude of the surface gravity rises steeply from zero, and even a small amount of infalling matter gives the inner horizon a nonzero surface gravity.

\subsection{Shell evolution}\label{shell-evolution}

To study mass inflation we use the spherically symmetric model of Ori \citep{Ori:1991zz}, in which an outgoing null shell crosses a continuous stream of ingoing null dust. Let \(v\) be the advanced time outside the shell and \(R_{\mathrm{s}}(v)\) its radius. We denote the integration constants outside and inside the shell by \(M_1(v)\) and \(M_2(v)\) and the corresponding metric functions by \(f_{1,2}=f-2M_{1,2}/r\). The shell is null, and the matching condition \(f_1^{-1}\,\mathrm{d}M_1/\mathrm{d}v=f_2^{-1}\,\mathrm{d}M_2/\mathrm{d}v\) holds at \(r=R_{\mathrm{s}}\) \citep{Barrabes:1991ng, Carballo-Rubio:2021bpr}. The shell radius and the jump of the Misner-Sharp mass across the shell, \(\Delta M=M_2-M_1\), then evolve according to
\begin{equation}\protect\phantomsection\label{eq:inflation-shell}{
\begin{aligned}
\frac{\mathrm{d}R_{\mathrm{s}}}{\mathrm{d}v}&=\frac{1}{2}f_1(R_{\mathrm{s}}),\\
\frac{\mathrm{d}\Delta M}{\mathrm{d}v}&=-\frac{2}{R_{\mathrm{s}}f_1(R_{\mathrm{s}})}\frac{\mathrm{d}M_1}{\mathrm{d}v}\,\Delta M,
\end{aligned}
}\end{equation}
where the second equation is exact because the metric function is linear in the mass.

We take \(\Delta M>0\), as for a shell of positive energy, and let the shell start in the trapped region outside the maximum of \(rf\). It remains there as \(M_1\) increases if the final mass perturbation is zero or in the allowed range. Since \(f_1<0\) in this region, the jump grows. If it grows without bound, the curvature on the inner side of the shell diverges, because the leading term of the Kretschmann scalar for large \(M_2\) is \(48M_2^2/R_{\mathrm{s}}^6\).

The growth of the jump depends on how \(f_1\) evolves along the shell. By Equation~\ref{eq:inflation-shell} the product \(R_{\mathrm{s}}f_1(R_{\mathrm{s}})=R_{\mathrm{s}}f(R_{\mathrm{s}})-2M_1\) satisfies
\begin{equation}\protect\phantomsection\label{eq:inflation-rate}{
\frac{\mathrm{d}}{\mathrm{d}v}\left[R_{\mathrm{s}}f_1(R_{\mathrm{s}})\right]=\frac{1}{2}(rf)'f_1-2\frac{\mathrm{d}M_1}{\mathrm{d}v},
}\end{equation}
with \((rf)'\) and \(f_1\) evaluated at \(R_{\mathrm{s}}\). The first term describes the free approach of the shell to the horizon and the second the effect of the ingoing radiation. When the radiation dominates the late-time motion the two terms balance, and the relative growth rate of \(\Delta M\) is then \(|(rf)'|/(2R_{\mathrm{s}})\).

We assume that the ingoing radiation decays at late times as a power law \citep{Price:1971fb, Price:1972pw}, \(M_1=\delta M-\beta v^{-p}\) with \(\beta,p>0\), and first consider the tuned mass, \(\delta M=0\). Without radiation the shell approaches \(r_-\) as \(v^{-1/2}\) (Section~\ref{sec:horizons}), so that \(f_1\) decays as \(v^{-3/2}\). The outcome depends on how the tail compares with this power. For \(p>3/2\) the radiation is negligible in the motion of the shell, and the relative growth rate of \(\Delta M\) is proportional to \(v^{1/2-p}\), which is integrable. For \(p=3/2\) the two effects are of the same order. For \(p<3/2\) the radiation dominates and the shell follows the zero of \(f_1\) between the two extrema of \(rf\), since departures from this zero relax at a rate proportional to \(v^{-2p/3}\), faster than the relative rate \(p/(3v)\) at which the zero approaches \(r_-\). The relative growth rate of \(\Delta M\) is then \(|f'''(r_-)|(R_{\mathrm{s}}-r_-)^2/4\), which decreases only as \(v^{-2p/3}\). As \(v\to\infty\) we find
\begin{equation}\protect\phantomsection\label{eq:inflation-tuned}{
\begin{aligned}
\ln\Delta M&\to\mathrm{const.}, && p>\tfrac{3}{2},\\
\ln\Delta M&\simeq\frac{3\beta}{r_-s}\ln v, && p=\tfrac{3}{2},\\
\ln\Delta M&\simeq\frac{|f'''(r_-)|}{4(1-2p/3)}\left[\frac{12\beta}{r_-|f'''(r_-)|}\right]^{2/3}v^{1-2p/3}, && p<\tfrac{3}{2}.
\end{aligned}
}\end{equation}
Here \(s\) is the positive root of \(|f'''(r_-)|s^3/6-s=2\beta/r_-\), and at \(p=3/2\) the shell approaches \(r_-\) as \(R_{\mathrm{s}}-r_-\simeq s\,v^{-1/2}\).

By Equation~\ref{eq:inflation-tuned}, the mass jump stays bounded for \(p>3/2\), grows as a power of \(v\) for \(p=3/2\) and as a stretched exponential for \(p<3/2\). In the last case the relative growth rate of \(\Delta M\) is, to leading order, the magnitude of the surface gravity of the static solution with the instantaneous exterior mass, given by Equation~\ref{eq:inflation-gravity} with \(|\delta M|=\beta v^{-p}\). This rate tends to zero too slowly for its integral to converge.

In studies of mass inflation Price\textquotesingle s law is usually taken to give \(p\geq11\) \citep{Carballo-Rubio:2021bpr}, well above the threshold. For such tails there is no mass inflation at the tuned mass, and the Misner-Sharp mass on the inner side of the shell tends to \(r_-/2+\Delta M\), with \(\Delta M\) the late-time value of the jump. For metrics in which the inner horizon remains degenerate when the mass varies, the Misner-Sharp mass on the inner side of the shell was found numerically to remain bounded for \(p=12\) \citep{Carballo-Rubio:2022kad, Feng:2026sra}. In one of these models it tends to \(r_-/2\) \citep{Feng:2026sra}. In our model the mass inside the shell itself differs from the tuned value by \(\Delta M\), and this region has no triple horizon.

The threshold \(p=3/2\) is known from two-dimensional dilaton gravity. For an outgoing null particle that crosses ingoing radiation near a triple root, mass inflation occurs for \(p<3/2\) but not for \(p>3/2\), with similar behavior expected in four dimensions \citep{ChanMann1994}. In that approximation the mass of the particle is proportional to \(v^{3/2-p}\). It therefore grows only as a power of \(v\) below the threshold and vanishes at late times above it, where the jump in our model tends to a nonzero constant. For continuous ingoing and outgoing radiation the mass function stays finite at \(p=3/2\), although the integral over the ingoing flux that determines it diverges logarithmically \citep{Cai1996}. In contrast, in our model the mass jump grows without bound in this case.

With a nonzero final mass perturbation in the allowed range the shell approaches the displaced horizon instead, where \(|(rf)'|/(2r)=|\kappa_-|\). Thus, the relative growth rate of \(\Delta M\) tends to \(|\kappa_-|\) for every \(p>0\), and the jump grows exponentially however small the mass perturbation is. For \(p>1\) its leading behavior is
\begin{equation}\protect\phantomsection\label{eq:inflation-growth}{
\Delta M\propto v^{-(p+1)}e^{|\kappa_-|v},
}\end{equation}
which is the usual law for metric functions linear in the mass \citep{Ori:1991zz, Carballo-Rubio:2021bpr}. For positive mass perturbations above the allowed range there is no inner horizon, and the shell reaches the center at finite \(v\).

What depends on the size of the mass perturbation is when the growth begins. For \(p>3/2\) we define the onset time \(v_{\mathrm{on}}\) as the time at which \(\Delta M\) is larger than its late-time value at the tuned mass by a factor of \(e\), for the same initial shell radius and mass jump. For a small mass perturbation the shell first approaches \(r_-\) algebraically, as at the tuned mass. At \(v\sim|\kappa_-|^{-1}\), when \(|f_1|\sim|\kappa_-|^{3/2}\) in units of \(M_{\mathrm{ADM}}\), the approach to the displaced horizon becomes exponential and remains so until the ingoing radiation dominates. The contribution of this free approach to \(|f_1|\) then decreases as \(|\kappa_-|^{3/2}e^{-|\kappa_-|v}\), whereas the ingoing radiation contributes \(2\beta p\,v^{-(p+1)}/(r_-|\kappa_-|)\). Growth sets in when the two terms become comparable, because the relative growth rate is inversely proportional to \(|f_1|\) and is then of order \(|\kappa_-|\). Taking the logarithm of their ratio, we obtain
\begin{equation}\protect\phantomsection\label{eq:inflation-onset}{
|\kappa_-|v_{\mathrm{on}}-(p+1)\ln\left(|\kappa_-|v_{\mathrm{on}}\right)=\left(p-\frac{3}{2}\right)\ln\frac{1}{M_{\mathrm{ADM}}|\kappa_-|}+O(1).
}\end{equation}
A similar logarithm determines when an outgoing null trajectory begins to follow a slowly moving inner horizon \citep{Carballo-Rubio:2024dca}.

Since \(|\kappa_-|\propto|\delta M|^{2/3}\), Equation~\ref{eq:inflation-onset} implies that the onset becomes arbitrarily late as \(\delta M\to0\), and for \(p>3/2\) the limits \(\delta M\to0\) and \(v\to\infty\) of the mass jump do not commute.

\begin{figure}
\centering
\includegraphics[keepaspectratio,alt={Left: mass jump in units of its initial value Delta M sub 0 at the tuned mass for three decay exponents, and for delta M equals plus or minus 10 to the power minus 3 M sub ADM with p equals 12. In all cases beta equals 10 to the power minus 3 M sub ADM to the power p plus 1 and R sub s equals 3 r sub minus at v equals M sub ADM. Right: surface gravity of the displaced inner horizon. Circles mark the mass perturbations used in the left panel. The gray line shows the equation cited in the caption. Both panels are for sigma equals 12, and M sub ADM is the ADM mass at delta M equals 0.}]{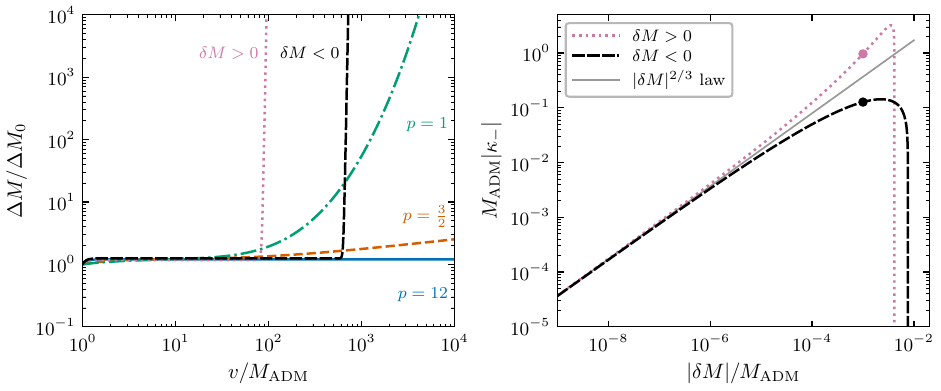}
\caption{Left: mass jump in units of its initial value \(\Delta M_0\) at the tuned mass for three decay exponents, and for \(\delta M=\pm10^{-3}M_{\mathrm{ADM}}\) with \(p=12\). In all cases \(\beta=10^{-3}M_{\mathrm{ADM}}^{p+1}\) and \(R_{\mathrm{s}}=3r_-\) at \(v=M_{\mathrm{ADM}}\). Right: surface gravity of the displaced inner horizon. Circles mark the mass perturbations used in the left panel. The gray line shows Equation~\ref{eq:inflation-gravity}. Both panels are for \(\sigma=12\), and \(M_{\mathrm{ADM}}\) is the ADM mass at \(\delta M=0\).}\label{fig:mass-inflation}
\end{figure}

The evolution at \(\sigma=12\) is shown in Figure~\ref{fig:mass-inflation}. At the tuned mass the mass jump grows at late times as a power of \(v\) for \(p=3/2\) and as a stretched exponential for \(p=1\) (Equation~\ref{eq:inflation-tuned}). For \(p=12\) it soon approaches a constant, with a total increase by a factor of \(1.20\), whereas for \(\delta M=\pm10^{-3}M_{\mathrm{ADM}}\) it stays close to this value until \(v_{\mathrm{on}}\simeq85M_{\mathrm{ADM}}\) and \(640M_{\mathrm{ADM}}\), respectively, and then grows exponentially (Equation~\ref{eq:inflation-growth}). The onset is later for the negative mass perturbation because its surface gravity is smaller, \(M_{\mathrm{ADM}}|\kappa_-|\simeq0.13\) compared to \(0.97\). At these mass perturbations the surface gravity already deviates considerably from Equation~\ref{eq:inflation-gravity}.

For two colliding shells in a fixed polymerized vacuum theory, a power-law amplification was found near the triple horizon \citep{Liu:2026ltw}. In that calculation the region before the collision is exactly inner-extremal, whereas in our model only the final exterior mass has the tuned value.

\section{Conclusion}\label{sec:conclusion}

We have shown that Einstein gravity coupled to a fixed theory of nonlinear electrodynamics admits regular magnetic black holes with a triple inner horizon and a simple event horizon. The Lagrangian is the sum of two Fan-Wang terms with positive weights and reduces to Maxwell theory in the weak-field limit. In the regular Bardeen, Hayward and Fan-Wang solutions \(2m/r\) has a single nondegenerate maximum, and a horizon is at most double. With two sufficiently different scales it can also have a stationary inflection point, which is where the triple horizon forms.

Such black holes require a fine-tuning of both the theory and the solution. For each scale ratio \(\sigma>\sigma_{\mathrm{c}}=5+2\sqrt{6}\simeq9.90\) a triple inner horizon requires one particular ratio of the weights, which is a condition on the theory. In a theory that satisfies it, only one magnitude of the magnetic charge gives such a horizon, and regularity then fixes the mass. As \(\sigma\to\sigma_{\mathrm{c}}\) the two horizons merge into a quadruple horizon.

The stability of the exterior requires a larger separation of the scales than the triple horizon does. For \(\sigma\geq\sigma_\star\simeq10.824\) the exterior has no exponentially growing modes, whereas for \(\sigma_{\mathrm{c}}<\sigma<\sigma_\star\) an angular Laplacian instability extends outside the event horizon, as shown in Figure~\ref{fig:causal-stability}. Type II perturbations then have growing modes for all sufficiently large \(\ell\). Since the largest growth rate becomes proportional to \(\ell\) at large \(\ell\), the linearized initial-value problem is ill-posed without a short-wavelength cutoff.

The energy conditions do not distinguish between the two cases, since they constrain the tangential pressure, whereas the angular instability depends on its radial derivative. All four of them hold at and outside the event horizon for every \(\sigma>\sigma_{\mathrm{c}}\).

Turning to the interior, we have found that the vanishing surface gravity of the inner horizon suppresses mass inflation only for a black hole of one particular mass. In the spherical shell model with an ingoing power-law tail, the mass jump remains bounded if the final exterior mass has the tuned value and is approached faster than \(v^{-3/2}\), as in two-dimensional dilaton gravity \citep{ChanMann1994, Cai1996}. At fixed charge and couplings a small mass perturbation \(\delta M\) of either sign leaves a simple inner horizon with surface gravity proportional to \(|\delta M|^{2/3}\), and the mass jump grows exponentially. For tails that decay faster than the threshold, a smaller mass perturbation delays the growth and lowers its rate. A black hole close to the tuned mass therefore behaves like an inner-extremal one for a long time before mass inflation sets in. The inner-extremal metrics of \citep{Carballo-Rubio:2022kad} keep their triple horizon when the mass varies, whereas in our theory accretion itself moves the black hole away from the tuned mass.

Even at the tuned mass the interior remains unstable beyond spherical symmetry. For every \(\sigma>\sigma_{\mathrm{c}}\) there are short-wavelength angular instabilities near the center and in an interval between the two horizons. The latter occurs for magnetic solutions of any twice continuously differentiable \(\mathcal{L}(\mathcal{F})\) with such horizons, and so cannot be avoided by choosing a different Lagrangian of this kind.

An open question concerning the exterior is which multipole first becomes unstable for \(\sigma_{\mathrm{c}}<\sigma<\sigma_\star\). Answering this question requires solving the perturbation equations at finite \(\ell\). For \(\sigma>\sigma_\star\) these equations determine the quasinormal frequencies, which may show how the instability is approached.

In the interior, the shell model can be extended by replacing the outgoing shell with continuous outgoing radiation. This would show whether a bounded mass is enough to avoid a curvature singularity at the inner horizon. In two dimensions it is not, since the curvature can diverge at bounded mass if the exterior mass approaches its final value as \(v^{-p}\) with \(3/2<p<2\) \citep{Cai1996}. Finally, an evolution beyond spherical symmetry could show whether angular perturbations of a given multipole number become large between the horizons before mass inflation sets in.

\appendix

\section{Uniqueness of the crossing}\label{sec:crossing}

In this appendix we show that the event horizon and the outer boundary of the angular instability coincide for exactly one scale ratio on the inner-extremal branch. We first compare the two radii at two values of \(\sigma\). At \(\sigma=12\), where \(x_-=4\), the cubic in Equation~\ref{eq:horizons-cubic} satisfies \(C(18)<0\), and since all positive solutions of Equation~\ref{eq:admissibility-angular} lie below \(3\sigma/2=18\), this gives \(x_+>18>x_{\Omega,3}\). At \(\sigma=10\), where \(x_-=5\), we have \(C(9)>0\) and hence \(x_+<9\), while the left-hand side of Equation~\ref{eq:admissibility-angular} is negative at \(x=9\), so that \(x_{\Omega,3}>9\). Both roots are simple and vary continuously with \(\sigma\), so they coincide for some \(10<\sigma<12\).

For uniqueness we eliminate \(x\). If \(x_+=x_{\Omega,3}\), the cubic \(C\) in Equation~\ref{eq:horizons-cubic} and the left-hand side of Equation~\ref{eq:admissibility-angular} have a common root, so their resultant with respect to \(x\) must vanish. With Equation~\ref{eq:horizons-family} and \(w_2/w_1=\sigma B/A\) from Equation~\ref{eq:horizons-tuning}, both become rational functions of \(x_-\), and we take the resultant of their reduced numerators. It contains the factors
\begin{equation}\protect\phantomsection\label{eq:crossing-factors}{
\begin{gathered}
(x_--3)^2(x_--1)^4(x_--2)^{10}x_-^{10}(x_-+1)^{10},\\
(x_-^2-6x_-+3)(x_-^2-2x_-+3)^{15},
\end{gathered}
}\end{equation}
none of which vanishes for \(3<x_-<3+\sqrt{6}\). The remaining factor is a polynomial of degree twenty in \(x_-\).

To count its zeros we substitute \(x_-=3+3\tau/(1+\tau)\), which maps \(\tau>0\) to \(3<x_-<6\) and therefore covers the whole branch. After multiplication by \((1+\tau)^{20}\) the coefficients in descending powers of \(\tau\) are, up to an overall sign, eight negative ones followed by thirteen positive ones. By Descartes\textquotesingle{} rule there is only one positive zero, and since \(\sigma\) is a decreasing function of \(x_-\), the two radii coincide for at most one scale ratio. Together with the crossing found above this gives exactly one, \(\sigma_\star\), with \(x_+<x_{\Omega,3}\) for \(\sigma<\sigma_\star\) and \(x_+>x_{\Omega,3}\) for \(\sigma>\sigma_\star\).

\section{Potentials of the coupled perturbations}\label{sec:potentials}

Here we give the potential \(V\) in Equation~\ref{eq:stability-wave} for type II, following \citep{Chaverra:2016ttw}. The electromagnetic invariant and Lagrangian there are both one quarter of ours, so the first derivative of the Lagrangian with respect to the invariant is unchanged. Let \(\lambda=(\ell-1)(\ell+2)\). The potential contains two combinations \citep{Chaverra:2016ttw}
\begin{equation}\protect\phantomsection\label{eq:stability-combinations}{
\begin{aligned}
d_\ell&=\lambda+\frac{6m}{r}-2m',\\
b_\ell&=\lambda+\frac{4Q_m^2}{r^2}\mathcal L_{\mathcal F}.
\end{aligned}
}\end{equation}
Using Equation~\ref{eq:magnetic-mass-gradient}, we obtain for \(\ell\geq2\)
\begin{equation}\protect\phantomsection\label{eq:stability-even}{
\begin{aligned}
V^{\mathrm{II}}_{11}&=\frac{1}{r^2d_\ell}\left[\ell(\ell+1)\lambda-2f\lambda+(d_\ell-\lambda)\,rf'\right]
+\frac{2f\lambda b_\ell}{r^2d_\ell^2},\\
V^{\mathrm{II}}_{12}&=-\frac{\sqrt{4\lambda\mathcal L_{\mathcal F}}\,Q_m}{r^3}
\left[\frac{1}{d_\ell}\left(\lambda+1-f+2m'+2fc_\Omega^2\right)+\frac{2fb_\ell}{d_\ell^2}\right],\\
V^{\mathrm{II}}_{22}&=c_\Omega^2\frac{\ell(\ell+1)}{r^2}+\frac{4\mathcal L_{\mathcal F}Q_m^2}{r^4d_\ell}\left(\lambda+1-f+2m'+4fc_\Omega^2\right)\\
&\quad+\mathcal L_{\mathcal F}^{-1/2}\,\partial_r\bigl(f\,\partial_r\mathcal L_{\mathcal F}^{1/2}\bigr)+\frac{8f\mathcal L_{\mathcal F}Q_m^2b_\ell}{r^4d_\ell^2}.
\end{aligned}
}\end{equation}
On the regular branch \(m/r^3\) is strictly decreasing by Equation~\ref{eq:magnetic-mixture-mass}, so \(d_\ell>\lambda\) and the potential is regular for all \(r>0\).

For the dipole we use the gauge-invariant electromagnetic equation of \citep{Moreno:2002gg} in its magnetic form \citep{Chaverra:2016ttw}. Its potential is \(fV^{\mathrm{II}}_{22}\) with \(\lambda=0\) in Equation~\ref{eq:stability-even}. For \(\ell=1\) the metric perturbation contributes to the electromagnetic equation even though there is no independent gravitational wave, whereas the dipole equation of \citep{Nomura:2020tpc} reduces in the Maxwell limit to the test Maxwell equation even at nonzero charge.

\section*{Data Availability}
No experimental or observational data were used in this study. All figures can be reproduced from the equations and parameter values presented. The code used for the numerical results and figures is available from the authors upon reasonable request.

\section*{Conflicts of Interest}
The authors declare no conflicts of interest.

\section*{AI Use Disclosure}
The authors used AI tools, mainly Claude Opus 5.6 and GPT-6.3 Astra, for derivations, numerical code and figures, literature comparison and drafting. The authors directed this work, checked the results and text, and take full responsibility for the content.

\bibliography{references.bib}

\end{document}